\documentclass[preprint,authoryear,12pt]{elsarticle}
 \usepackage{amsmath,amssymb,amsthm,amsfonts,mathrsfs,mathtools}
 \usepackage{graphicx,booktabs,bm}
 \usepackage[utf8]{inputenc}
 \usepackage{enumitem}
 \usepackage[colorlinks=true,linkcolor=blue,citecolor=blue]{hyperref}
 
 \newtheorem{thm}{Theorem}[section]
 
 \newtheorem{lem}[thm]{Lemma}
 
 \theoremstyle{remark}
 
 \numberwithin{equation}{section}
 \numberwithin{table}{section}
 \numberwithin{figure}{section}

 \def\vep{\varepsilon}
 \def\R{\mathbb{R}}
 \def\E{\mathbb{E}}
 \def\P{\mathbb{P}}
 \def\bX{\bm{X}}
 
 \def\bZ{\bm{Z}}
 \def\bV{\bm{V}}
 \def\Xs{\bm{X}^{\ast}}
 \def\Zs{\bm{Z}^{\ast}}
 \def\hbZ{\hat{\bm{Z}}}
 \def\hbY{\hat{\bm{Y}}}
 \def\bI{\bm{I}}
 \def\br{\bm{r}}
 \def\be{\bm{e}}
 \def\bbt{\bm{\beta}}
 \def\bbm{\bm{m}}
 \def\bdelta{\bm{\delta}}
 \def\bDelta{\bm{\Delta}}
 \def\bxi{\bm{\xi}}
 \def\hH{\hat{\bm{H}}}
 
 \def\bSig{\bm{\Sigma}}
 \def\hGam{\hat{\bm{\Gamma}}}
 \def\bGamma{\bm{\Gamma}}
 \def\hgam{\hat{\bm{\gamma}}}
 \def\bgam{\bm{\gamma}}
 \def\tcM{\widetilde{\mathcal M}}
 \def\cA{\mathcal{A}}
 \def\cD{\mathcal{D}}
 \def\cE{\mathcal{E}}
 \def\cF{\mathcal{F}}
 \def\cJ{\mathcal{J}}
 \def\cM{\mathcal{M}}
 \def\cS{\mathcal{S}}
 \def\cT{\mathcal{T}}
 \def\cU{\mathcal{U}}
 \def\hcbZ{\hat{\bm{\mathcal{Z}}}}
 \def\hcZ{\hat{\mathcal{Z}}}
 \def\taumin{\tau_{\min}}
 \def\taumax{\tau_{\max}}
 \def\lamdmin{\lambda_{\min}}
 \def\lamdmax{\lambda_{\max}}
 \def\fmin{f_{\min}}
 \def\fmax{f_{\max}}
 \def\ximin{\xi_{\min}}
 \def\Rc{\mathcal{R}}
 \def\EBIC{\mathrm{EBIC}}
 \def\argmin{\operatorname*{arg\,min}}
 \def\argmax{\operatorname*{arg\,max}}
 \def\tcA{\widetilde{\mathcal{A}}}
\def\tGam{\widetilde{\bm{\Gamma}}}
\def\tRc{\widetilde{\mathcal{R}}}
\def\hcM{\widehat{\mathcal M}}
\def\hbbt{\hat{\bm\beta}}

\begin{document}
\allowdisplaybreaks
\begin{frontmatter}

\title{\large Corrected Profiled Forward Feature Screening \\ for Ultrahigh Dimensional Partially Linear Models with Measurement Error}

\author[1]{Juan Li}
\author[2]{Weijia Jia}
\author[3]{Weixing Song\corref{cor}}
\cortext[cor]{Corresponding author}
\ead{weixing@ksu.edu}

\address[1]{School of Mathematics and Statistics, Shanxi University, Taiyuan, Shanxi, 100030}
\address[2]{Department of Statistics, University of Illinois Urbana-Champaign, Champaign, IL 61820}
\address[3]{Department of Statistics, Kansas State University, Manhattan, KS, 66506}

\begin{abstract}
 In this paper, we propose a forward feature screening method for ultrahigh-dimensional partially linear models with covariates contaminated by measurement errors. After smoothing out the nonparametric component using boundary-corrected kernel, a bias-corrected sum of squared residuals is constructed and serves as the building block for the proposed method. With probability tending to one as the sample size increases, we show that the solution path contains all relevant predictors. We further show that the model selected by a corrected extended Bayesian information criterion, with a penalty calibrated to the noise level of the corrected criterion, contains the true model with probability tending to one. The same results continue to hold when the measurement error covariance matrix is estimated from replicate measurements. The finite-sample performance of the proposed method is evaluated through simulation studies and an application to gene expression data on bone mineral density.
\end{abstract}

\end{frontmatter}

%% =====================================================================
\section{Introduction}\label{sec1}
%% =====================================================================

 Variable selection for high dimensional data has been dominated by penalized methods. The LASSO procedure from \cite{Tibshirani1996} is computationally attractive but shrinks large coefficients resulting in biased estimates, while the SCAD, MCP penalties and the adaptive LASSO remove this bias and enjoy the oracle property, see \cite{FanLi2001}, \cite{ZhangCH2010}, \cite{Zou2006} and \cite{FanLv2010} for more information. \cite{XieHuang2009} extended SCAD to partially linear models with a diverging number of covariates. In the ultra-high dimensional settings, however, penalized methods face simultaneous challenges of computational efficiency, statistical accuracy and algorithmic stability, see \cite{FanLv2008}, which motivates a two-stage strategy in which a fast screening step first reduces the dimension to a moderate size and standard statistical inference procedures are then applied in the second step. The sure independence screening (SIS) of \cite{FanLv2008} ranks predictors by their marginal correlations with the response, and it has been extended to generalized linear models in \cite{FanSong2010}, additive models in \cite{FanFengSong2011} and varying coefficient models in \cite{FanMaDai2014}. Model-free screening procedures are proposed to avoid specifying a working model, and these methods include the SIRS procedure of \cite{ZhuLiLiZhu2011}, the DC screening of \cite{LiZhongZhu2012}, the Kolmogorov filter and its fused version in \cite{MaiZou2013,MaiZou2015}, and the one based on the Wasserstein distance utilities in \cite{TianWang2025} and \cite{LiZhaoTang2026}. Since all of these methods evaluate each predictor separately, they may miss predictors that are jointly but not marginally important. The PC-simple algorithm of \cite{BuhlmannKalisch2010} alleviates this problem through partial correlations.

 Forward regression (FR) addresses the same problem with a sequential manner, a direct adoption of the classical forward variable selection procedure in linear regression models. \cite{wang2009} showed that the RSS is screening consistent for ultrahigh dimensional linear models under normality of the predictors and the error, and that the final model can be chosen by the extended Bayesian information criterion (EBIC) of \cite{ChenChen2008}. Forward regression screening has been extended to linear models with interaction effect in \cite{hao2014}, varying coefficient models in \cite{ChengHondaZhang2016}, additive models in \cite{ZhongDuanZhu2020} and the Cox model in \cite{HongZhengLi2019}. For partially linear models, \cite{LiangWangTsai2012} removed the nonparametric part by profiling with the local linear smoothing and proposed a profiled RSS (PFR) procedure; \cite{LiLiLianTong2017} extended PFR to varying coefficient partially linear models.

 In many applications, the covariates cannot be measured precisely. For example, gene expression levels are measured with technical noise, dietary intakes in nutritional studies are recorded through questionnaires, and exposure variables in environmental studies are obtained from monitors at nearby locations. More examples can be found in \cite{Carroll2006}.
 Variable selection in measurement error regression models has received considerable attention in the statistical literature. \citet{LiangHardleCarroll1999} studied corrected estimation in partially linear errors-in-variables models, and \citet{LiangLi2009} developed penalized least squares and quantile regression procedures for variable selection in partially linear measurement error models. \citet{MaLi2010} proposed a general variable selection framework based on penalized estimating equations. In the high-dimensional setting, \citet{LohWainwright2012} developed a bias-corrected regularization procedure and established statistical and computational guarantees despite the nonconvexity of the corrected objective function. To circumvent the nonconvexity issue, \citet{DattaZou2017} proposed the convex conditioned Lasso, which replaces the bias-corrected Gram matrix with a positive semidefinite approximation. More recently, \citet{NghiemEtAl2023} developed corrected sure independence screening and corrected penalized marginal screening procedures for high-dimensional linear measurement error models and established their sure screening properties. Despite
 these advances, marginal screening procedures may fail to identify relevant predictors whose marginal associations with the response are weak or vanish due to the dependence structure among covariates. Moreover, the development of sequential feature screening procedures for ultrahigh-dimensional partially linear measurement error models remains relatively unexplored. In this paper, we try to fill this void by extending the forward screening idea in \cite{wang2009} and \cite{LiangWangTsai2012} to partially linear regression models with measurement errors.

 The rest of the paper is organized as follows. Section \ref{sec2} describes the corrected PFR screening procedure, Section \ref{sec3} presents the technical conditions and the main theoretical results on the sure screening properties of the proposed method. Simulation results are reported in Section \ref{sec4}, a real data example is analysed in Section \ref{sec5}, and Section \ref{sec6} concludes with a discussion. A boundary-corrected kernel is constructed in Appendix \ref{secA} which is used in the simulation studies and real data application, auxiliary inequalities are given in Appendix \ref{secB}, and the proofs of the main theoretical results are collected in Appendix \ref{secC}.

 \section{Methodology}\label{sec2}

 Let $\bX=(X_1,\ldots,X_d)^T$ be a $d$-dimensional covariate vector, $U$ a scalar covariate supported on $[0,1]$ and $Y$ a scalar response. Instead of observing $\bX$ directly, we observe its surrogate $\bZ$. These random variables obey the partially linear measurement error model
   \begin{equation}\label{eq2.1}
     Y=\bX^T\bbt+g(U)+\vep,\quad   \bZ=\bX+\bV,
   \end{equation}
 where $\bbt\in\R^d$ is an unknown coefficient vector, $g$ is an unknown univariate function, $\vep$ is a random error with $\E(\vep|\bX,U)=0$, and $U$ is not a component of $\bX$. The measurement error $\bV$ has mean zero and known covariance matrix $\bSig_V$,  and is independent of $(\bX,U,\vep)$. A feature $X_j$ is called active if $\beta_j\neq 0$. For convenience, a model is identified with an index set $\cM\subseteq\cF=\{1,\ldots,d\}$. Write $\cT=\{j:\beta_j\neq 0\}$ for the true model and $d_0=|\cT|$ for its size, and denote by $|\cA|$ the cardinality of a set $\cA$. Our aim is to recover a small model containing $\cT$ from the observations $(\bZ_i,U_i,Y_i)$, $i=1,\ldots,n$, when $d$ grows exponentially in $n$.

 For convenience, write $\bbm(u)=\E(\bX|U=u)=(m_1(u),\ldots,m_d(u))^T, \mu(u)=\E(Y|U=u)$, $\Xs=\bX-\bbm(U)$, $\Zs=\bZ-\bbm(U)$, and $Y^\ast=Y-\mu(U)$. Note that $E(\bZ|U)=E(\bX|U)$, we have
  \begin{equation*}
    Y^\ast=\Zs{}^T\bbt+\eta, \quad \Zs=\Xs+\bV, \quad \eta=\vep-\bV^T\bbt.
  \end{equation*}
Further denote $\bSig=\mathrm{Cov}(\Xs)$, $\bSig_Z=\mathrm{Cov}(\Zs)$.
 By the independence of $\bV$ and $(\Xs, U, \vep)$,
   \begin{equation}\label{eq2.2}
     \bSig_Z=\E(\Zs\Zs{}^T)=\bSig+\bSig_V, \quad \E(\Zs Y^\ast)=\bSig\bbt=(\bSig_Z-\bSig_V)\bbt .
   \end{equation}
 Consequently, least squares on the surrogates estimates $\bSig_Z^{-1}\bSig\bbt$, which is attenuated and generally not sparse. If the PFR were applied to $\Zs$, then it would screen for the support of $\bSig_Z^{-1}\bSig\bbt$ rather than for $\cT$.

 Since $\bbm(U)$ and $\mu(U)$ are unknown, they must be estimated first. In this paper, their estimates are constructed using a leave-one-out smoother with a boundary-corrected kernel instead of the local linear smoother used by \cite{LiangWangTsai2012}. For more information on boundary-corrected kernels, see \cite{Lejeune1992}, \cite{Jones1993}, \cite{ChengFanMarron1997}, \cite{ZhangKarunamuni1998}, and for the local linear smoother, see \cite{FanGijbels1996}.  Both smoothers correct the bias at the endpoints of the support of $U$, and their estimates are equally accurate. We use the boundary-corrected kernel because it makes the theoretical analysis simpler. Its boundary correction does not depend on the data, so the smoother is essentially an average of independent terms, and leaving out the current observation removes the terms that would otherwise couple each observation with its own estimate. Standard exponential inequalities then apply directly. The weights of the local linear smoother depend on the whole sample through its local design moments, which makes the same arguments longer and more technical.

 To be specific, let $K$ be a kernel, $h=h_n$ a bandwidth, $K_h(v)=h^{-1}K(v/h)$, and let $\{K_{h,u}:u\in[0,1]\}$ be a boundary-corrected kernel based on $K_h$. The required conditions on $K_{h,u}(\cdot)$ are listed in \ref{C3} below, and an explicit construction is given in Appendix \ref{secA}.
 Let $\{(Y_i, \bZ_i, U_i)_{i=1}^n\}$ be a sample of size $n$ from \eqref{eq2.1}. Write $K_{il}=K_{h,U_i}(U_l)$ and $\bZ_i=(Z_{i1},\ldots,Z_{id})^T$. We estimate the density $f$ of $U$ and the conditional means by
   \begin{equation}\label{eq2.3}
     \hat f(u)=\frac1n\sum_{l=1}^nK_{h,u}(U_l),\qquad
     \hat m_s(U_i)=\frac{\sum_{l\neq i}K_{il}Z_{ls}}{(n-1)\hat f(U_i)},\qquad
     \hat \mu(U_i)=\frac{\sum_{l\neq i}K_{il}Y_{l}}{(n-1)\hat f(U_i)},
   \end{equation}
 for $s=1,\ldots,d$. The numerators are based on leave-one-out boundary-corrected kernel estimators, whereas the denominator is a leave-in boundary-corrected kernel estimator.

 Based on the above estimators, the profiled surrogates and responses are $\hbZ_i=\bZ_i-\hat\bbm(U_i)$ and $\hat Y_i=Y_i-\hat\mu(U_i)$. With the profiling errors $\bdelta_i=\bbm(U_i)-\hat\bbm(U_i)=(\delta_{i1},\ldots,\delta_{id})^T$ and $\delta^Y_i=\mu(U_i)-\hat\mu(U_i)$, we have
   \begin{equation}\label{eq2.4}
     \hbZ_i=\Zs_i+\bdelta_i,\qquad \hat Y_i=Y^\ast_i+\delta^Y_i .
   \end{equation}
 Let $\hcbZ=[\hbZ_1,\ldots,\hbZ_n]^T$ and $\hbY=(\hat Y_1,\ldots,\hat Y_n)^T$, and let $\hcZ_j$ denote the $j$-th column of $\hcbZ$.

 Define the corrected Gram matrix and the corrected cross moment
   \begin{equation}\label{eq2.45}
     \hGam=n^{-1}\hcbZ^T\hcbZ-\bSig_V, \quad \hgam=n^{-1}\hcbZ^T\hbY.
   \end{equation}
 By \eqref{eq2.2}, $\hGam$ and $\hgam$ estimate $\bSig$ and $\bSig\bbt$, respectively. For $\cS\subseteq\cF$ let $\hGam_{\cS}$ and $\hgam_{\cS}$ be the corresponding sub-matrix and sub-vector, and $\hGam_{j\cS}$ the row of $\hGam$ indexed by $j$ and the columns in $\cS$. If $\hGam_{\cS}$ is positive definite, the corrected least squares estimator on $\cS$ is $\hat\bbt_{\cS}=\hGam_{\cS}^{-1}\hgam_{\cS}$, and its corrected RSS is defined by 
  $$ \Rc(\cS)=\frac{1}{n}\sum_{i=1}^n(\hat Y_i-\hat\bZ_{i\cS}^T\hat\bbt_{\cS})^2-\hat\bbt_{\cS}^T(\bSig_{u})_{\cS}\hat\bbt_{\cS}=\frac1n\|\hbY\|^2-\hgam_{\cS}^T\hGam_{\cS}^{-1}\hgam_{\cS},$$ 
 and in particular, define $\Rc(\emptyset)=n^{-1}\|\hbY\|^2$. For $\cS\subseteq\cF$ with $\hGam_{\cS}$ positive definite and $j\notin\cS$, denote
 $$
   s_j(\cS)=\hat\Gamma_{jj}-\hGam_{j\cS}\hGam_{\cS}^{-1}\hGam_{\cS j},\qquad t_j(\cS)=\hat\gamma_j-\hGam_{j\cS}\hGam_{\cS}^{-1}\hgam_{\cS},\qquad D_j(\cS)=t_j^2(\cS)/s_j(\cS).
 $$
 If $s_j(\cS)>0$, then $\hGam_{\cS\cup\{j\}}$ is positive definite, we can show that the decrement of the corrected RSS from $\cS$ to $\cS\cup\{j\}$ is given by
   \begin{equation}\label{eq2.5}
     \Rc(\cS)-\Rc(\cS\cup\{j\})=D_j(\cS).
   \end{equation}

 \subsection{Corrected Profile Forward Regression Screening}
 By \eqref{eq2.5}, at each step of screening, the corrected analogue of the FR of \cite{wang2009} and the PFR of \cite{LiangWangTsai2012} adds the predictor with the largest corrected decrease $D_j(\cS)$. Unlike the residual sum of squares (RSS), however, the corrected criterion is computed from the matrix $\hGam$, which might not be positive semidefinite when $d>n$, and this raises two difficulties that do not occur without measurement error. First, $D_j(\cS)=t_j^2(\cS)/s_j(\cS)$ is large whenever the corrected Schur complement $s_j(\cS)$ is close to zero, so candidates with a nearly singular $s_j(\cS)$ would be selected even they are simply noises. Second, after a few spurious predictors have entered, the corrected Gram matrix $\hGam_{\cS}$ of the current model can become nearly singular, $\Rc(\cS)$ then decreases without bound, and further corrected steps could be driven by noise. We therefore add two safeguards. Candidates are considered only if $s_j(\cS)\geq\tau_0$, and once the smallest eigenvalue of the corrected Gram matrix of the next model would fall below $\tau_1$, the path continues with naive steps. For a naive step, let $D_j^{N}(\cS)$ be the naive decrease, defined as $D_j(\cS)$ with $\hGam$ replaced by $n^{-1}\hcbZ^T\hcbZ$, that is, the decrease in the RSS of the least squares fit of $\hbY$ on $\hcbZ_{\cS}$ when $j$ is added. Since $n^{-1}\hcbZ^T\hcbZ$ is positive semidefinite, the naive decrease is always well defined, and the naive steps keep the remaining part of the path informative. Neither safeguard is active asymptotically, as shown in Section \ref{sec3}, so they matter only in finite samples. Fix constants $\tau_0,\tau_1>0$, whose choice is discussed in Section \ref{sec4}, the CPFR screening procedure is summarized below.\vskip 0.1in

 \underline{\bf CPFR Screening Procedure}
 \begin{enumerate}[label=\textit{Step \arabic*.},leftmargin=5em]
   \item Set $\cS^{(0)}=\emptyset$ and declare the algorithm to be in the corrected mode.
   \item For $k=1,\ldots,L$, where $L\leq n-1$ is the length of the solution path:
   \begin{enumerate}[label=(\alph*),leftmargin=0em]
     \item In the corrected mode, let $\cJ_k=\{j\notin\cS^{(k-1)}:s_j(\cS^{(k-1)})\geq\tau_0\}$ and $a_k=\argmax_{j\in\cJ_k}D_j(\cS^{(k-1)})$. If $\cJ_k$ is empty or $\lamdmin(\hGam_{\cS^{(k-1)}\cup\{a_k\}})<\tau_1$, switch permanently to the naive mode and go to (b).
     \item In the naive mode, let $a_k=\argmax_{j\notin\cS^{(k-1)}}D^{N}_j(\cS^{(k-1)})$.
     \item Set $\cS^{(k)}=\cS^{(k-1)}\cup\{a_k\}$.
   \end{enumerate}
 \end{enumerate}

  The constraint $s_j\geq\tau_0$ and the safeguard $\lamdmin(\hGam_{\cS})\geq\tau_1$ do not affect the asymptotic behavior of CPFR. By Theorem \ref{thm3.1} below, both are inactive during the first steps of the path with probability tending to one when $\tau_0,\tau_1$ are below a certain threshold, so the path then consists of corrected steps only. When $\bSig_V=0$, CPFR reduces to the PFR of \cite{LiangWangTsai2012} with the smoother \eqref{eq2.3}.

  \subsection{CPFR with Extended BIC Pruning}

  The CPFR screening procedure produces a solution path containing $L$ nested candidate models. In real application, we have to decide which model along the solution path should be chosen for later statistical analysis. In the following, we propose an extended BIC (EBIC) to achieve this goal.

  In the linear regression without measurement error, the ordinary BIC is defined as $\log(\mathrm{RSS}(\cS))+n^{-1}|\cS|\log n$. It is derived as an approximation to a Bayesian posterior with uniform prior over all models. When $d$ is large, a uniform prior over models is far from uniform over model sizes. In particular, there are $d\choose k$ models of size $k$, a number that grows rapidly with $k$ while $k$ is small relative to $d$. So the prior puts most of its mass on larger models. In ultrahigh dimensions BIC is therefore too lenient, since with many candidates, some spurious predictor almost always reduces the RSS enough to dominate $\log n/n$. As a result, FR with BIC keeps adding variables. Instead of putting a uniform prior over all models, \cite{ChenChen2008} assign each model size $k$ comparable prior weight, which amounts to multiplying the prior of each model of size $k$ by ${d\choose k}^{-\varphi}$, $\varphi\in[0,1]$. The extended BIC (EBIC) is thus defined as $\log\mathrm{RSS}(\cS)+n^{-1}|\cS|\log n+2n^{-1}\varphi\log{d\choose |\cS|}$. Since $\log{d\choose k}\approx k\log d$ when $k$ is much smaller than $d$, the EBIC can be approximated by $\log\mathrm{RSS}(\cS)+n^{-1}|\cS|(\log n+2\varphi\log d)$. We can see that $\varphi=0$ corresponds to the ordinary BIC, and $\varphi=1$ gives the version used by \cite{wang2009} and \cite{LiangWangTsai2012}. In our setup, $\mathrm{RSS}$ is replaced by $\Rc$.

  However, a heuristic calculation shows that for an inactive predictor $j$, the corrected decrease is approximately $ H_j^2/\sigma_{jj}$ if the residualization on $\cS$ is ignored, where $\sigma_{jj}$ denotes the $j$-th diagonal entries of $\bSig$, and $H_j= n^{-1}\sum_i\{Z^\ast_{ij}\eta_i+(\bSig_V\bbt)_j\}$ is the leading term of the $j$-th coordinate of the centered score $\hH=\hgam-\hGam\bbt$,  its mean relative to $\Rc\approx\E\vep^2$ is $\phi_j/n$ with $\phi_j=\{(\sigma_{jj}+\sigma_{V,jj})/\sigma_{jj}\}\,\E\eta^2/\E\vep^2\geq1$, whereas for the naive criterion the corresponding ratio is about $1/n$, where $\sigma_{V,jj}$ is the $j$-th diagonal entries of $\bSig_V$. The usual EBIC penalty is therefore too small for $\Rc$ by the factor $\phi_j$, which can be several times larger than one when the measurement error is substantial. Define
 $$
   \hat\phi(\cM)=\hat\phi_0\,\frac{\mathrm{RSS}(\cM)}{\Rc(\cM)},\qquad \hat\phi_0=\mathrm{median}_{1\leq j\leq d}\frac{\hat\Gamma_{jj}+\sigma_{V,jj}}{\hat\Gamma_{jj}},
 $$
 where $\mathrm{RSS}(\cM)$ is computed from the least squares fit of $\hbY$ on $\hcbZ_{\cM}$, which is close to $\E\eta^2$ when $\cM\supseteq\cT$ and $|\cM|$ is small. The calibrated corrected EBIC is defined as
   \begin{equation}\label{eq2.6}
     \EBIC(\cM)=\log\Rc(\cM)+\hat\phi(\cM)\frac{|\cM|}{n}\big(\log n+2\log d\big).
   \end{equation}
 Let $\hat m=\argmin_{m\in\cA}\EBIC(\cS^{(m)})$, where $\cA$ is the set of $m\in\{1,\ldots,L\}$ such that $\hGam_{\cS^{(m)}}$ is positive definite and $\Rc(\cS^{(m)})>0$, and let $\hat\cM=\cS^{(\hat m)}$.

 When $\bSig_V=0$, $\Rc(\cM)=\mathrm{RSS}(\cM)$, $D_j(\cS)$ is the usual decrease in the RSS, $\hat\phi_0=\hat\phi=1$, the safeguard is irrelevant, and CPFR reduces to the PFR of \cite{LiangWangTsai2012} with the smoother \eqref{eq2.3}. Unlike the naive RSS, $\Rc(\cM)$ need not be positive in finite samples, even when $\hGam_{\cM}$ is positive definite, since $\hGam_{\cM}\preceq n^{-1}\hcbZ_{\cM}^T\hcbZ_{\cM}$, the corrected fit $\hgam_{\cM}^T\hGam_{\cM}^{-1}\hgam_{\cM}$ can exceed $n^{-1}\|\hbY\|^2$. This is why \eqref{eq2.6} is restricted to the set $\cA$. By Theorem \ref{thm3.1} below, $\hGam$ is well conditioned on all small models with probability tending to one. For the same reason, \eqref{eq2.6} is well defined for any path length $L\leq n-1$, a model with a perfect least squares fit has $\Rc\leq0$ and is excluded from $\cA$. The theory in Section \ref{sec3} only requires $L$ to exceed a lower bound of smaller order than $n$ (Theorem \ref{thm3.2}), so in particular $L=n-1$ is allowed. One choice of $L$ in practice is discussed in Section \ref{sec4}. \vskip 0.1in

 When the sample size is small and the measurement error is substantial, the corrected criterion becomes noisy, so the calibrated EBIC penalty is large relative to the signal, and the corrected path becomes ill-conditioned after only a few steps. As a result, CPFR tends to stop before all relevant predictors have entered. To partially prevent such a conservativeness of CPFR, we consider a two-stage variant, naive PFR with backward elimination (CPFR-BE). In the first stage, the naive PFR applied to $(\hcbZ,\hbY)$ with the ordinary EBIC selects a candidate model $\tilde\cM$. In the second stage, predictors are removed from $\tcM$ one at a time by backward elimination, each time removing the predictor whose removal increases $\Rc$ the least, and the final model is chosen along this backward sequence by the uncalibrated corrected EBIC. Because the candidate model is small, $\hGam_{\tcM}$ is typically well conditioned, and the second stage removes the inactive predictors that the naive procedure selects because of the measurement error. The first stage targets $\bSig_Z^{-1}\bSig\bbt$ rather than $\bbt$, so the theory of Section \ref{sec3} covers this variant only conditionally on the first stage retaining all relevant predictors. See Theorem \ref{thm3.45}.
 
  \underline{\bf CPFR-BE Procedure}
 \begin{enumerate}[label=\textit{Step \arabic*.},leftmargin=5em]
   \item (Naive PFR.) Run RSS on $(\hcbZ,\hbY)$ with the naive decrease $D_j^N$: set $\cS_N^{(0)}=\emptyset$ and, for $k=1,\ldots,L$, let $a_k=\argmax_{j\notin\cS_N^{(k-1)}}D_j^N(\cS_N^{(k-1)})$ and $\cS_N^{(k)}=\cS_N^{(k-1)}\cup\{a_k\}$.
   \item (Candidate model.) Let $\tilde m=\argmin_{1\leq m\leq L}\{\log\mathrm{RSS}(\cS_N^{(m)})+mn^{-1}(\log n+2\log d)\}$ and $\tcM=\cS_N^{(\tilde m)}$. If $\hGam_{\tcM}$ is not positive definite, replace $\tcM$ by the longest initial segment of the naive path whose corrected Gram matrix is positive definite. Let $\tilde k=|\tcM|$.
   \item (Corrected backward elimination.) Set $\cM_{\tilde k}=\tcM$. For $m=\tilde k,\ldots,2$, compute $\hat\bbt_{\cM_m}=\hGam_{\cM_m}^{-1}\hgam_{\cM_m}$ and remove
       $j_m=\argmin_{j\in\cM_m}\hat\beta_{\cM_m,j}^2/(\hGam_{\cM_m}^{-1})_{jj},$
       the predictor whose removal increases $\Rc$ the least; set $\cM_{m-1}=\cM_m\setminus\{j_m\}$.
   \item (Selection.) Let $\hat m=\argmin\{\log\Rc(\cM_m)+mn^{-1}(\log n+2\log d)\}$ over $m\in\{1,\ldots,\tilde k\}$ with $\Rc(\cM_m)>0$, and $\hat m=1$ if there is no such $m$. Return $\hcM=\cM_{\hat m}$ and $\hat\bbt_{\hcM}=\hGam_{\hcM}^{-1}\hgam_{\hcM}$.
 \end{enumerate}

 Unlike \eqref{eq2.6}, the ordinary EBIC in Step 2 requires $L$ to be well below $n$. Since $\mathrm{RSS}(\cS_N^{(n)})=0$, the criterion equals $-\infty$ at $m=n$, and the RSS collapses over the last steps of the naive path, so a full path would lead to the selection of an almost saturated model.

%% =====================================================================
\section{Theoretical properties}\label{sec3}
%% =====================================================================
In this section, we establish the screening consistency properties of the proposed CPFR and EBIC procedures by starting with some notations. For a matrix $A=(a_{jk})$, let $\lamdmin(A)$ and $\lamdmax(A)$ denote the smallest and largest eigenvalues. $\|A\|_{\max}=\max_{j,k}|a_{jk}|$, $\|A\|_1=\max_k\sum_j|a_{jk}|$, $\|A\|_\infty=\max_j\sum_k|a_{jk}|$, $\|A\|_2=\lamdmax^{1/2}(A^TA)$ and $\|A\|_F=\{\mathrm{tr}(A^TA)\}^{1/2}$. For a function $q$ on $[0,1]$, $\|q\|_\infty=\sup_u|q(u)|$, and for a vector, $\|\cdot\|$ and $\|\cdot\|_\infty$ are the Euclidean and maximum norms. Throughout, $c$ and $C$ denote certain universal positive constants, whose exact values may depend on the context.

To proceed, we assume the underlying model and the kernel functions satisfy the following regularity conditions.
 \begin{enumerate}[label=(C\arabic*),leftmargin=4em]
   \item\label{C1} $U$ has a density $f$ on $[0,1]$ with $0<\fmin\leq f(u)\leq\fmax<\infty$.
   \item\label{C2} Each $q\in\{f,\ m_jf\ (j=1,\ldots,d),\ \mu f\}$ is continuously differentiable on $[0,1]$ and, uniformly in $q$, $|q(x)-q(u)-q'(u)(x-u)|\leq C|x-u|^2$ for all $x,u\in[0,1]$. Moreover, $\max_{j}\|m_j\|_\infty\leq C$ and $\|\mu\|_\infty\leq C$.
   \item\label{C3} $K$ is a bounded, symmetric, second-order kernel supported on $[-1,1]$. The corrected-boundary kernels $K_{h,u}$ satisfy, uniformly in $u\in[0,1]$ and $h\in(0,1/2]$,
     \begin{enumerate}[label=(C3.\arabic*),leftmargin=3em]
       \item $\int_0^1K_{h,u}(x)\,dx=1$, $\int_0^1(x-u)K_{h,u}(x)\,dx=0$, $\int_0^1(x-u)^2|K_{h,u}(x)|\,dx\leq Ch^2$;
       \item $K_{h,u}(x)=K_h(x-u)$ for $u\in[h,1-h]$ and $x\in[0,1]$;
       \item for all $u,v\in[0,1]$, we have $|K_{h,u}(v)|\leq C/h$, $\int_0^1|K_{h,u}(x)|\,dx\leq C$ and $\int_0^1|K_{h,x}(v)|f(x)\,dx\leq C$.
     \end{enumerate}
   \item\label{C4} Conditional on $U$, the components of $\Xs$ and $Y^\ast$ are uniformly sub-Gaussian, that is, for some $\rho>0$, $\E\{\exp(\lambda W)| U=u\}\leq\exp(\rho^2\lambda^2/2)$ for all $\lambda\in\R$, $u\in[0,1]$ and $W\in\{X_1^\ast,\ldots,X_d^\ast,Y^\ast\}$.
   \item\label{C5} $\E(\vep|\bX,U)=0$, $\E\{\exp(\lambda\vep)|\bX,U\}\leq\exp(\sigma_\vep^2\lambda^2/2)$ for all $\lambda\in\R$, and $\E\vep^2\geq\sigma_0^2>0$.
   \item\label{C6} There are positive constants $\taumin$, $\taumax$ with $2\taumin<\lamdmin(\bSig)\leq\lamdmax(\bSig)<\taumax/2$, and $0<\tau_0,\tau_1\leq\taumin$.
   \item\label{C7} $\|\bbt\|\leq C_\beta$ and $\beta_{\min}:=\min_{j\in\cT}|\beta_j|\geq\nu_\beta n^{-\ximin}$ for constants $C_\beta,\nu_\beta,\ximin>0$.
   \item\label{C8} $h=n^{-\alpha}$ with $\alpha\in(0,1)$, $\log d\leq\nu n^{\xi}$ and $d_0\leq\nu n^{\xi_0}$ for constants $\nu,\xi,\xi_0>0$, and $\alpha+\xi+2\xi_0+4\ximin<1$, $3\xi_0+4\ximin<8\alpha$.
   \item\label{C9} $\bV$ is independent of $(\bX,U,\vep)$, $\E\bV=0$, $\mathrm{Cov}(\bV)=\bSig_V$ is known, and $\E\exp(\bm a^T\bV)\leq\exp(\rho_V^2\|\bm a\|^2/2)$ for all $\bm a\in\R^d$.
 \end{enumerate}

 Conditions \ref{C1}--\ref{C3} are standard in semiparametric regression, and \ref{C6}--\ref{C8} are the eigenvalue, signal strength and dimensionality conditions used for RSS. Similar conditions are also used in \cite{wang2009}. Condition \ref{C6} is imposed on the covariance of the true profiled covariates, not of the surrogates. Although \ref{C6} is stated for the full matrix $\bSig$, the proofs only use the eigenvalues of the principal sub-matrices $\bSig_{\cM}$ with $|\cM|$ of order $n^{\xi_0+2\ximin}$. By \ref{C4} and \ref{C9}, each component of $\Zs=\Xs+\bV$ is conditionally sub-Gaussian given $U$ with parameter $(\rho^2+\rho_V^2)^{1/2}$, and by \ref{C5}, \ref{C7} and \ref{C9}, $\eta=\vep-\bV^T\bbt$ is conditionally sub-Gaussian given $(\bX,U)$ with parameter $(\sigma_\vep^2+\rho_V^2C_\beta^2)^{1/2}$. Condition \ref{C5} allows the error to be heteroscedastic, non-normal and dependent on $(\bX,U)$. Condition \ref{C8} implies $nh/\log(nd)\to\infty$, and any $(\xi,\xi_0,\ximin)$ with $\xi+6\xi_0+12\ximin<1$ admits an $\alpha$ satisfying \ref{C8}.
 In particular, $\log d$ may grow as fast as $n^{\xi}$ with $\xi$ close to $1-\alpha$. Conditional sub-Gaussianity of $\Xs$ in \ref{C4} ensures that products of profiled covariates are sub-exponential and that the noise in the smoothers is controlled conditionally on $\cU$, the $\sigma$-field generated by $U_1,\ldots, U_n$. The second-order smoothness in \ref{C2} gives bias of order $h^2$.

 We start with a result on the eigenvalues of $\hat\Gamma_{\cM}$ for the model $\cM$, which is analogous to Lemma 1 in \cite{wang2009} and Lemma A.4 in \cite{LiangWangTsai2012} for the corrected and profiled design.
 \begin{thm}\label{thm3.1}
  Assume \ref{C1}--\ref{C4} and \ref{C9}. There exist constants $c,C,C_0>0$ such that, for all $n$ large enough, all $s,t\in\cF$ and all $\theta\in(0,1]$ with $\theta\geq C_0\{h^2+(nh)^{-1}\}^2$,
  $$
     \P\left(|\hat\Gamma_{st}-\sigma_{st}|\geq\theta\right)\leq Cn\exp\left(-cnh\theta^2\right),
  $$
  where $\sigma_{st}$ is the $(s,t)$ entry of $\bSig$. If we further assume that \ref{C6}-\ref{C8} hold, then with probability tending to one,
   \begin{equation}\label{eq3.1}
    \taumin\leq\min_{|\cM|\leq\kappa_n}\lamdmin(\hGam_{\cM})\leq\max_{|\cM|\leq\kappa_n}\lamdmax(\hGam_{\cM})\leq\taumax,
   \end{equation}
  where $\kappa_n=C_{\kappa}n^{\xi_0+2\xi_{\min}}$ and $C_{\kappa}$ is a sufficiently large constant.
 \end{thm}

 Theorem \ref{thm3.1} implies that although $\hGam$ itself is indefinite when $d > n$, all of its principal sub-matrices of size at most $\kappa_n$ are uniformly well conditioned.

 We further state that the proposed CPFR procedure is screening consistent. That is, with probability tending to $1$, the solution path of CPFR contains all relevant predictors within a limited number of steps.

 \begin{thm}\label{thm3.2}
  Assume \ref{C1}--\ref{C9} hold and that the path length satisfies $L\geq K_n$, where $K_n=\lceil C_Kn^{\xi_0+2\xi_{\min}}\rceil$ for a sufficiently large constant $C_K$. Then $\P\big(\cT\subseteq\cS^{(K_n)}\big)\to1$ as $n\to\infty$.
 \end{thm}
 Note that the constants $C_{\kappa}$ in Theorem \ref{thm3.1} and $C_{K}$ in Theorem \ref{thm3.2} are different. A relationship between these two constants can be found in the proof of Theorem \ref{thm3.2}.
 The following theorem shows that $\hcM$ contains the true model with probability tending to one.

 \begin{thm}\label{thm3.3}
  Assume \ref{C1}--\ref{C9} and $L\geq K_n$ with $K_n$ as in Theorem \ref{thm3.2}, and let $\hcM$ be the model selected by the EBIC defined in \eqref{eq2.6}, with either the calibrated factor $\hat\phi(\cM)$ or $\hat\phi\equiv1$. Then $\P\big(\cT\subseteq\hcM\big)\to1$ as $n\to\infty$.
 \end{thm}
 
 For the CPFR-BE procedure, its screening consistency can be established if the initial naive PFR step is able to find all the true covariates. Recall that in the CPFR-BE procedure described in section 2, Step 1 and 2 provide a candidate model $\tcM$, $\tilde k=|\tcM|$, and Step 3 produces the backward path $\tcM=\cM_{\tilde k}\supset\cM_{\tilde k-1}\supset\cdots\supset\cM_1$ by removing the variable with index
  $$
   j_m=\arg\min_{j\in\cM_m}D_j(\cM_m\setminus\{j\}),\qquad D_j(\cM\setminus\{j\})=\frac{\hat\beta_{\cM,j}^2}{(\hGam_{\cM}^{-1})_{jj}},\qquad \hbbt_{\cM}=\hGam_{\cM}^{-1}\hgam_{\cM};
  $$
 then Step 4 returns $\hcM=\cM_{\hat m}$ as the final model with $\hat m=\arg\min_m\{\log\Rc(\cM_m)+m\,p_n\}$, $p_n=n^{-1}(\log n+2\log d)$. The screening consistency of the CPFR-BE procedure is summarized in the following theorem.

\begin{thm}\label{thm3.45}
  In addition to (C1)--(C9), further assume that 
   $\P\big(\cT\subseteq\tcM,\ |\tcM|\leq\kappa_n-d_0\big)\to1$, with $\kappa_n$ as in Theorem 3.1.
  Then $\P(\cT\subseteq\hcM)\to1$. Moreover, with probability tending to one, the backward path passes through the true model, $\cM_{d_0}=\cT$, and $\hcM\subseteq\tcM$.
\end{thm}

 The above theoretical results are established under the assumption of known $\bSig_V$ which is rather restrictive in real application. One common practice to avoid such an assumption in measurement error literature is to estimate it using replications. In addition to $(U_i,Y_i)$, suppose that we can also  observe $\bZ_{i1}=\bX_i+\bV_{i1}$ and $\bZ_{i2}=\bX_i+\bV_{i2}$, $i=1,\ldots,n$. Then we apply the proposed CPFR and EBIC procedures to the averaged surrogates $\bZ_i=(\bZ_{i1}+\bZ_{i2})/2$, whose measurement error $\bV_i=(\bV_{i1}+\bV_{i2})/2$ has covariance $\bSig_V=\mathrm{Cov}(\bV_{i1})/2$ when $\bV_{i1}$ and $\bV_{i2}$ are independent and identically distributed, as assumed in \ref{C9r} below. Accordingly, $\bSig_V$ in $\hGam$, $\hat\phi_0$ and in the corrected estimator should be replaced by
   \begin{equation}\label{eq3.2}
     \hat\bSig_V=\frac1{4n}\sum_{i=1}^n(\bZ_{i1}-\bZ_{i2})(\bZ_{i1}-\bZ_{i2})^T.
   \end{equation}
 Since $\bZ_{i1}-\bZ_{i2}=\bV_{i1}-\bV_{i2}$, the estimator does not involve $\bX_i$, and it is unbiased for $\bSig_V$.
 We replace \ref{C9} by the following condition.
 \begin{enumerate}[label=(C9$'$),leftmargin=3em]
   \item\label{C9r} The vectors $\bV_{i1}$ and $\bV_{i2}$ are independent copies of a random vector $\tilde\bV$, independent of $(\bX_i,U_i,\vep_i)$, with $\E\tilde\bV=0$ and $\E\exp(\bm a^T\tilde\bV)\leq\exp(\rho_V^2\|\bm a\|^2/2)$ for all $\bm a\in\R^d$,
 \end{enumerate}
 Under this condition, we have the following theorem.

 \begin{thm}\label{thm3.4}
  Assume \ref{C1}--\ref{C8} and \ref{C9r}, and in addition $\xi+3\xi_0+4\ximin<1$. Then the following hold.
  \begin{enumerate}[label=(\roman*)]
    \item There is a constant $c>0$ such that $\P(|\hat\sigma_{V,st}-\sigma_{V,st}|\geq\theta)\leq2\exp(-cn\theta^2)$ for all $s,t\in\cF$ and $\theta\in(0,1]$, where $\hat\sigma_{V,st}$ and $\sigma_{V,st}$ are the entries of $\hat\bSig_V$ and $\bSig_V$. Consequently $\|\hat\bSig_V-\bSig_V\|_{\max}=O_p\big((\log d/n)^{1/2}\big)$.
    \item With $\hat\bSig_V$ in place of $\bSig_V$, Theorem \ref{thm3.1}, Theorem \ref{thm3.2}, Theorem \ref{thm3.3} and Theorem \ref{thm3.45} hold.
  \end{enumerate}
 \end{thm}

 The additional condition $\xi+3\xi_0+4\ximin<1$ is needed because the estimation error of $\hat\bSig_V$ enters the corrected score through $(\hat\bSig_V-\bSig_V)\bbt$, whose maximum norm is of order $(d_0\log d/n)^{1/2}$. Two replicates per subject are an additional data requirement. With $r\geq2$ replicates the same argument applies to the average of the replicates and the within-subject sample covariance.

%% =====================================================================
\section{Simulation studies}\label{sec4}
%% =====================================================================

In this section, we conduct numerical simulation studies and real data application to evaluate the finite sample performance of the proposed screening procedures. Comparison studies with other existing methods are also made to showcase their effectiveness in feature screening. In each simulation setting, we choose $n\in\{200,400,800,1000\}$ and $d\in\{500,2000\}$, and each simulation is replicated $B=200$ times.  The measurement error $\bV$ is normal with mean $0$ and covariance matrix $\bSig_V$, independent of $(\bX,U,\vep)$, where $\bSig_V=\sigma_V^2\bI_d$ in Simulations 1 and 3 and $\sigma_V^2\in\{0.3,0.6\}$. The off-diagonal structure of $\bSig_V$ in Simulation 2 is described below. In all three simulation studies $\mathrm{Var}(X_j^\ast)=1$ and $\mathrm{Var}(V_j)=\sigma_V^2$ for $j=1,\ldots,d$, so the reliability ratios $\mathrm{Var}(X_j^\ast)/\mathrm{Var}(Z_j^\ast)$ are $0.77$ and $0.625$ for $\sigma_V^2=0.3$ and $0.6$, respectively. \vskip 0.1in

Let $\mathcal{T}$ denote the true set of active predictors, and let $\widehat{\mathcal{M}}^{(r)}$ and $\widehat{\beta}^{(r)}$ denote the selected model and the estimated coefficient vector in the $r$th
replication, respectively, for $r=1,\ldots,B$. We evaluate the performance of each method using the coverage probability (CP), correct selection percentage (CS), percentage of correct zero (CZ), Percentage of incorrect zeros (IZ), average
selected-model size (Size), relative
estimation error (RE). These criteria are defined as
\begin{align*}
  \mathrm{CP}&=\frac{100}{B}\sum_{r=1}^{B}I\{\cT\subseteq\widehat{\mathcal{M}}^{(r)}\},\quad
  \mathrm{CS}=\frac{100}{B}\sum_{r=1}^{B}I\{\widehat{\mathcal{M}}^{(r)}=\mathcal{T}\}, \quad
  \mathrm{Size}=\frac{1}{B}\sum_{r=1}^{B}|\widehat{\mathcal{M}}^{(r)}|, \\[3pt]
  \mathrm{CZ}&=\frac{100}{B(d-d_0)}\sum_{r=1}^{B}\sum_{j=1}^d I\{j\notin\widehat{\mathcal{M}}^{(r)}\}I\{j\notin\cT\},\quad
  \mathrm{IZ}=\frac{100}{Bd_0}\sum_{r=1}^{B}\sum_{j=1}^d I\{j\notin\widehat{\mathcal{M}}^{(r)}\}I\{j\in\cT\},\\[3pt]
  \mathrm{RE}&=\frac{100}{B}\sum_{r=1}^{B}\frac{(\widehat{\beta}^{(r)}-\beta)^T\widehat{\Sigma}^{*(r)}
      (\widehat{\beta}^{(r)}-\beta)}{\beta^T\widehat{\Sigma}^{*(r)}\beta}.
\end{align*}

Here $\widehat{\Sigma}^{*(r)}$ is the sample covariance matrix of the profiled true covariates $\bX_i^*=\bX_i-\bbm(U_i)$ in the $r$th replication. Although $\bX_i^*$ is not observable in practice, it is available in the simulation because the error-free covariates $\bX_i$ and the function $\bbm$ are known, as is the true $\beta$ required by RE. Since $\widehat{\Sigma}^{*(r)}$ does not depend on the surrogates, the estimated $\hat\bbm$ or $\bSig_V$, it provides the same criterion for all methods. In particular, weighting by the covariance of the surrogates would favor the attenuated naive estimates. Because $\widehat\beta^{(r)}$ and $\beta$ vanish outside $\widehat{\mathcal M}^{(r)}\cup\cT$, only the corresponding sub-matrix of $\widehat{\Sigma}^{*(r)}$ is needed in the computation. In the replicate-measurement experiment, we also report the average maximum entrywise error of the estimated measurement-error covariance matrix, $\mathrm{Err}=B^{-1}\sum_{r=1}^{B}\|\widehat{\Sigma}_{V}^{(r)}-\Sigma_V\|_{\max}$.

\subsection{Simulation Settings}

 \noindent {\it Simulation 1.} In this simulation study, the covariates, coefficients and nonparametric component follow Example 2 of \cite{LiangWangTsai2012}. $U$ is uniform on $[0,1]$ and independent of $\bX$, $\bX$ is normal with mean $0$ and covariance $\mathrm{Cov}(X_j,X_k)=0.5^{|j-k|}$, the regression coefficients $\beta_1=3$, $\beta_4=1.5$, $\beta_7=2$ and $\beta_j=0$ otherwise, $g(u)=\exp(3u)$, and $\vep$ is normal with variance chosen so that $R^2=\mathrm{Var}\{\bX^T\bbt+g(U)\}/\mathrm{Var}(Y)\approx 0.75$. \vskip 0.1in

 \noindent{\it Simulation 2.} The covariates and response are generated as in Simulation 1, but the measurement errors pairs $(V_1,V_2)$, $(V_4,V_5)$ and $(V_7,V_8)$ have correlation $-0.9$, and all other off-diagonal entries of $\bSig_V$ equal to zero, so that the error in each active covariate is strongly correlated with the error in an inactive neighbor. \vskip 0.1in

 \noindent{\it Simulation 3.} In this simulation study, we make the covariates depending on $U$ and the error depending on $(\bX,U)$: $X_j=\cos(2\pi U)+\tilde X_j$, where $\tilde\bX$ is independent of $U$ and normal with unit variances and pairwise correlations $0.5$, $\beta_j=5$ for $j\leq3$, $g(u)=10\sin(2\pi u)$, and $\vep=s(0.5+U)\{1+0.5\tanh(X_1)\}e$, where $e$ is uniform on $(-\sqrt3,\sqrt3)$ when $U<0.5$ and a standardized $\mathrm{Beta}(2,5)$ variable when $U\geq0.5$, and $s$ is chosen to be 9.16 so that $R^2\approx 0.75$. \vskip 0.1in

 We compare four main procedures. (1). The proposed CPFR, together with the corrected EBIC \eqref{eq2.6}. We denote this method as CPFR for short; (2). The two-stage variant CPFR-BE; (3). The naive method, denote by NBC, that ignores the measurement error, that is, PFR with the boundary-corrected smoother and the ordinary EBIC applied to $(\hcbZ,\hbY)$; (4). As a benchmark, we also implement the ORACLE procedure, which is PFR with the boundary-corrected smoother and the ordinary EBIC applied to the unobservable $\bX$. To show the effect of the safeguard and of the calibration, we also report CPFR-U, which uses the corrected path without the safeguard and the corrected EBIC with $\hat\phi\equiv 1$. All methods use the boundary-corrected kernel of Appendix \ref{secA} with triweight kernel and $h=0.5n^{-1/5}$, each solution path has length $L=\lfloor n/\log n\rfloor$, and $\tau_0$ and $\tau_1$ are $0.25$ and $0.3$ times the median of the diagonal entries of $\hGam$. Note that the constants $0.25$ and $0.3$ are practical choices rather than values implied by the theory. Condition \ref{C6} requires $\tau_0,\tau_1\leq\taumin<\lamdmin(\bSig)/2$, which holds asymptotically for any sufficiently small constants, whereas in finite samples a somewhat larger $\tau_1$ stops the corrected steps before the estimation error in $\hGam_{\cS}$ makes it ill conditioned. Since $s_j(\cS)\geq\lamdmin(\hGam_{\cS\cup\{j\}})$, the choice $\tau_0<\tau_1$ makes the safeguard the binding constraint, and $\tau_0$ only excludes candidates with nearly singular Schur complements. Section 4.4 shows that the results are insensitive to these constants over a wide range.\vskip 0.1in

 \noindent{\it Remark:} Following \cite{FanLv2008}, we set the path length to $L=\lfloor n/\log n\rfloor$ for all methods, rather than computing the full path of length $n$ as in \cite{wang2009} and \cite{LiangWangTsai2012}. This choice is compatible with the theory, since Theorems \ref{thm3.2} and \ref{thm3.3} only require $L\geq K_n$, and $K_n$ is of order $n^{\xi_0+2\ximin}=o(n/\log n)$ because $\xi_0+2\ximin<1$ under \ref{C8}. It is also needed in practice. In additional simulations with $L=n-1$, the full path in our implementation and the results of CPFR were unchanged, because the calibrated corrected EBIC only considers models with positive definite $\hGam_{\cS}$. The ordinary EBIC used by NBC and by the first stage of CPFR-BE, however, selected the largest model in every replication, since the RSS collapses over the last steps of the path and the penalty cannot offset it. A path length well below $n$ thus prevents this breakdown of the naive criterion while keeping all relevant predictors on the path with high probability.

\subsection{Results}

 Tables \ref{tab4.1}--\ref{tab4.3} report the results for each simulation. To summarize the results compactly, we also report the averages of each criterion over all combinations of the simulations, $d$ and $\sigma_V^2$ for a given $n$, see Table \ref{tab4.4}. All criteria are percentages computed on a common scale, every method is averaged over the same settings with equal weights, and the average can be interpreted as the expected performance on a setting drawn at random from the designs considered. The averages are therefore a fair basis for comparing methods, provided the comparison is not driven by a single setting. Five findings are observed.

 First, the naive method NBC is inconsistent. From Table \ref{tab4.4}, its CP increases to $100\%$ at $n=1000$, but it selects more predictors, and its average model size grows with $n$, from $2.73$ to $3.68$, $4.32$ and $4.53$. Averaged over all settings, its CS is $23.7\%$, $40.8\%$, $29.3\%$ and $26.4\%$ for $n=200$, $400$, $800$ and $1000$, and at $n=1000$ it falls to $0.0\%$ and $0.6\%$ in Simulations 2 and 3, where its average model size are $5.10$ and $5.26$, as seen from Tables \ref{tab4.2} and \ref{tab4.3}. When the measurement errors are correlated as in Simulation 2, the NBC is attracted to the inactive covariates $X_2$, $X_5$ and $X_8$, whose surrogates carry information about the errors in $Z_1$, $Z_4$ and $Z_7$; in Simulation 3, the equicorrelated covariates have the same effect. Its RE stays near $8\%$ at $n=800$ and $n=1000$, against $0.3\%$ for ORACLE, because its estimates are attenuated, as seen from Table \ref{tab4.3}. Even in Simulation 1, where the measurement errors are independent, its CS at $n=1000$ is $78.5\%$ and its RE is $8.3\%$, as shown in Table \ref{tab4.1}. This is the behavior anticipated in Section \ref{sec2}, since the NBC targets the non-sparse vector $\bSig_Z^{-1}\bSig\bbt$.

 Second, CPFR approaches the oracle as $n$ grows, in accordance with Theorems \ref{thm3.2} and \ref{thm3.3}. From Table \ref{tab4.4}, we can see that its average CP increases from $8.5\%$ to $67.4\%$, $98.4\%$ and $99.7\%$ for $n=200$, $400$, $800$ and $1000$, its CS from $8.4\%$ to $66.7\%$, $94.9\%$ and $96.3\%$, its average model size approaches $3$, and its RE decreases from $24.3\%$ to $6.3\%$, $1.1\%$ and $0.7\%$. At $n=1000$ its CS is $99.1\%$, $98.4\%$ and $91.4\%$ in Simulations 1--3, against $99.0\%$, $99.3\%$ and $99.5\%$ for ORACLE, and it is the only feasible method that comes close to the oracle in Simulation 3. At $n=1000$, the average model sizes of CPFR in Simulations 1--3 are $3.01$, $3.01$ and $3.10$, against $3.23$, $5.10$ and $5.26$ for the naive method.

 Third, CPFR is conservative when the sample size is small. For example, at $n=200$, its CP is $8.5\%$, against $27.6\%$ for the naive method, and its IZ is $46.5\%$, against $34.3\%$, because the calibrated penalty, which accounts for the larger noise level of the corrected criterion, is large relative to the signal when $n$ is small and the measurement error is large. In this case CPFR-BE is preferable. It has the highest CS of the feasible methods at $n=200$ and $n=400$ and the smallest RE, and it removes most of the false positives of NBC, for example, at $n=400$ in Simulation 2 its CS is $81.4\%$, against $21.6\%$ for NBC, as seen in Table \ref{tab4.2}. Across all settings its CS is never lower than that of the naive method by more than $0.5$ percentage points. Its CP is lower by at most $11.5$ points and its IZ higher by at most $5.3$ points, with the largest differences in Simulation 3, and its RE is larger only in Simulation 3, in all four settings with $n=200$ and in one setting with $n=400$. At $n=800$ and $n=1000$, however, CPFR-BE is overtaken by CPFR, especially in Simulation 3, where its CS is $51.4\%$ and $55.0\%$. The reason is that its candidate model is chosen by the naive method, which in Simulation 3 often contains inactive predictors that the backward elimination does not remove and its average model size is $3.53$ and $3.49$.

 Fourth, the safeguard is needed in finite samples but becomes less restrictive as $n$ grows. Without it, $\hGam_{\cS}$ becomes nearly singular after a few corrected steps, and the corrected decrements of spurious candidates become unstable. The number of corrected steps taken before the switch to the naive mode increases with $n$, as predicted by the theory. Averaged over replications it ranges from $2.2$ to $11.9$ across the settings with $n=200$, from $3.8$ to $19.3$ with $n=400$, from $6.3$ to $35.4$ with $n=800$, and from $7.2$ to $41.5$ with $n=1000$, and it is larger for the smaller measurement error.

 Fifth, the calibration of the penalty is essential. From Table \ref{tab4.4}, we can see that the EBIC of CPFR-U  uses $\hat\phi\equiv1$, has the highest CP among the feasible methods at $n=200$ and contains the true model in $99.3\%$ and $99.8\%$ of the replications at $n=800$ and $n=1000$, in agreement with Theorem \ref{thm3.3}. However, it never selects the true model, its average model size grows from $8.7$ to $44.8$ as $n$ increases from $200$ to $1000$, its CZ falls to $94.2\%$ at $n=1000$, and its RE exceeds $200\%$ because the corrected estimator is unstable on such large models. With the calibrated penalty, the model size is close to $3$ and the RE is the smallest among the feasible methods at $n=800$ and $n=1000$.

 In summary, ignoring the measurement error leads to attenuated estimates and, when the errors or the covariates are correlated, to the systematic selection of inactive predictors, and these defects do not disappear as $n$ grows. CPFR corrects both and is the recommended method for moderate and large samples. For small samples with large measurement error, CPFR-BE offers a better trade-off between coverage and correct selection.

\subsection{Estimated measurement error covariance}

 To examine Theorem \ref{thm3.4}, we generate two replicates $\bZ_{i1}=\bX_i+\bV_{i1}$ and $\bZ_{i2}=\bX_i+\bV_{i2}$ in each of Simulations 1--3, with $d=2000$, $n\in\{200,400,800,1000\}$ and $200$ replications. Each replicate has measurement error covariance $2\bSig_V$, with $\bSig_V$ as specified at the beginning of Section \ref{sec4}, so that the averaged surrogate $\bZ_i$ has error covariance $\bSig_V$ and the results are comparable with those of Section~4.2. We compare CPFR with the true $\bSig_V$, CPFR with $\hat\bSig_V$ in \eqref{eq3.2}, CPFR-BE with $\hat\bSig_V$, and NBC applied to $\bZ_i$. Table \ref{tab4.5} reports the results. The maximum entrywise error of $\hat\bSig_V$ over all $d^2=4\times10^6$ entries decreases at the rate $n^{-1/2}$, from about $0.12$ and $0.24$ at $n=200$ to $0.05$ and $0.10$ at $n=1000$ for $\sigma_V^2=0.3$ and $0.6$. Estimating $\bSig_V$ costs little. Averaged over the settings, the CP of CPFR with $\hat\bSig_V$ is $5.5\%$, $58.9\%$, $96.2\%$ and $99.0\%$ for $n=200$, $400$, $800$ and $1000$, against $5.8\%$, $60.6\%$, $97.4\%$ and $99.7\%$ with the true $\bSig_V$; the corresponding CS values are $5.5\%$, $58.0\%$, $89.4\%$ and $88.6\%$, against $5.8\%$, $59.6\%$, $94.8\%$ and $95.3\%$, and the RE is $30.8\%$, $9.3\%$, $2.1\%$ and $1.7\%$, against $28.1\%$, $8.0\%$, $1.2\%$ and $0.8\%$. The largest loss occurs in Simulation 3 with $\sigma_V^2=0.6$, where the CS drops from $80.0\%$ to $57.5\%$ at $n=800$ and from $82.0\%$ to $58.5\%$ at $n=1000$, because the estimation error of $\hat\bSig_V$ adds noise to the corrected decrements of the many correlated candidates. For this reason, the average CS with $\hat\bSig_V$ does not improve from $n=800$ to $n=1000$, although the RE continues to decrease. With either version of $\bSig_V$, the corrected method again improves on NBC, whose CS is $30.0\%$ at $n=800$ and $27.3\%$ at $n=1000$. CPFR-BE with $\hat\bSig_V$ has the highest CS and the smallest RE at $n=400$, and at $n=200$ it performs about as well as NBC in CP and RE while selecting smaller models.

\subsection{Sensitivity to the tuning constants}

 CPFR depends on the bandwidth $h=c_hn^{-1/5}$ and the thresholds $\tau_0=c_0\,\mathrm{med}_j\hat\Gamma_{jj}$ and $\tau_1=c_1\,\mathrm{med}_j\hat\Gamma_{jj}$. A sensitivity study is conducted here to evaluate the effects of the tuning constants on the screening procedure. Table \ref{tab4.6} reports the results when one of $c_0\in\{0.10,0.25,0.50\}$, $c_1\in\{0.15,0.30,0.50\}$ and $c_h\in\{0.3,0.5,0.8\}$ is changed from its default $(c_0,c_1,c_h)=(0.25,0.3,0.5)$, for Simulations 1--3 with $d=2000$, $\sigma_V^2=0.6$, $n\in\{200,400\}$ and $100$ replications. The simulation study shows that the selection results are insensitive to these choices. In fact, across all settings, CP and CS change by at most $4$ percentage points.

\begin{table}[htbp]
\centering\footnotesize\setlength{\tabcolsep}{3pt}\renewcommand{\arraystretch}{0.85}
\caption{Results for Simulation 1 (independent measurement errors).}
\label{tab4.1}
\begin{tabular}{rrl rrrrrr rrrrrr}
\toprule
 & & & \multicolumn{6}{c}{$\sigma_V^2=0.3$} & \multicolumn{6}{c}{$\sigma_V^2=0.6$}\\
\cmidrule(lr){4-9}\cmidrule(lr){10-15}
$d$ & $n$ & Method & CP & CS & CZ & IZ & Size & RE & CP & CS & CZ & IZ & Size & RE\\
\midrule
500 & 200 & CPFR & 23.0 & 23.0 & 99.99 & 28.5 & 2.19 & 14.1 & 4.0 & 4.0 & 99.99 & 41.8 & 1.81 & 22.9\\
 &  & CPFR-BE & 51.5 & 49.0 & 99.98 & 17.7 & 2.54 & 9.4 & 22.5 & 21.0 & 99.97 & 30.7 & 2.21 & 17.4\\
 &  & NBC & 52.0 & 49.5 & 99.98 & 17.5 & 2.55 & 12.5 & 23.0 & 21.5 & 99.97 & 30.5 & 2.21 & 25.1\\
 &  & ORACLE & 82.5 & 81.5 & 99.99 & 5.8 & 2.85 & 3.5 & 82.5 & 81.5 & 99.99 & 5.8 & 2.85 & 3.5\\
\addlinespace
 & 400 & CPFR & 92.5 & 92.0 & 100.00 & 2.7 & 2.94 & 2.0 & 58.5 & 58.5 & 99.99 & 14.0 & 2.62 & 6.7\\
 &  & CPFR-BE & 96.5 & 95.0 & 99.99 & 1.2 & 3.00 & 1.6 & 83.5 & 82.0 & 99.98 & 5.7 & 2.94 & 3.9\\
 &  & NBC & 96.5 & 94.0 & 99.99 & 1.2 & 3.02 & 5.4 & 84.0 & 80.0 & 99.97 & 5.5 & 2.98 & 13.9\\
 &  & ORACLE & 100.0 & 99.0 & 100.00 & 0.0 & 3.01 & 0.7 & 100.0 & 99.0 & 100.00 & 0.0 & 3.01 & 0.7\\
\addlinespace
 & 800 & CPFR & 100.0 & 99.5 & 100.00 & 0.0 & 3.00 & 0.6 & 99.0 & 97.5 & 100.00 & 0.3 & 3.00 & 1.0\\
 &  & CPFR-BE & 100.0 & 98.5 & 100.00 & 0.0 & 3.02 & 0.6 & 100.0 & 98.0 & 100.00 & 0.0 & 3.02 & 0.9\\
 &  & NBC & 100.0 & 95.0 & 99.99 & 0.0 & 3.05 & 4.9 & 100.0 & 70.5 & 99.94 & 0.0 & 3.31 & 12.4\\
 &  & ORACLE & 100.0 & 99.5 & 100.00 & 0.0 & 3.00 & 0.3 & 100.0 & 99.5 & 100.00 & 0.0 & 3.00 & 0.3\\
\addlinespace
 & 1000 & CPFR & 100.0 & 99.5 & 100.00 & 0.0 & 3.00 & 0.5 & 100.0 & 98.0 & 100.00 & 0.0 & 3.02 & 0.8\\
 &  & CPFR-BE & 100.0 & 100.0 & 100.00 & 0.0 & 3.00 & 0.5 & 100.0 & 96.0 & 99.99 & 0.0 & 3.04 & 0.8\\
 &  & NBC & 100.0 & 92.5 & 99.98 & 0.0 & 3.08 & 4.6 & 100.0 & 58.5 & 99.91 & 0.0 & 3.44 & 12.0\\
 &  & ORACLE & 100.0 & 99.0 & 100.00 & 0.0 & 3.01 & 0.3 & 100.0 & 99.0 & 100.00 & 0.0 & 3.01 & 0.3\\
\addlinespace
2,000 & 200 & CPFR & 17.0 & 17.0 & 100.00 & 31.8 & 2.08 & 16.0 & 1.5 & 1.5 & 100.00 & 47.3 & 1.64 & 27.7\\
 &  & CPFR-BE & 43.0 & 42.5 & 100.00 & 21.3 & 2.41 & 11.3 & 19.0 & 18.5 & 100.00 & 35.7 & 2.02 & 20.8\\
 &  & NBC & 43.0 & 42.5 & 100.00 & 21.3 & 2.41 & 14.0 & 19.0 & 18.5 & 99.99 & 35.7 & 2.03 & 27.8\\
 &  & ORACLE & 79.0 & 77.5 & 100.00 & 7.0 & 2.81 & 3.7 & 79.0 & 77.5 & 100.00 & 7.0 & 2.81 & 3.7\\
\addlinespace
 & 400 & CPFR & 87.0 & 87.0 & 100.00 & 4.3 & 2.88 & 2.7 & 52.5 & 52.5 & 100.00 & 16.3 & 2.52 & 7.9\\
 &  & CPFR-BE & 96.0 & 96.0 & 100.00 & 1.3 & 2.96 & 1.6 & 85.0 & 83.0 & 100.00 & 5.0 & 2.92 & 3.8\\
 &  & NBC & 96.5 & 95.5 & 100.00 & 1.2 & 2.98 & 5.2 & 85.5 & 82.5 & 100.00 & 4.8 & 2.93 & 13.6\\
 &  & ORACLE & 99.5 & 99.0 & 100.00 & 0.2 & 3.00 & 0.8 & 99.5 & 99.0 & 100.00 & 0.2 & 3.00 & 0.8\\
\addlinespace
 & 800 & CPFR & 100.0 & 99.5 & 100.00 & 0.0 & 3.00 & 0.6 & 99.5 & 99.0 & 100.00 & 0.2 & 3.00 & 1.0\\
 &  & CPFR-BE & 100.0 & 98.5 & 100.00 & 0.0 & 3.02 & 0.6 & 100.0 & 98.0 & 100.00 & 0.0 & 3.02 & 1.0\\
 &  & NBC & 100.0 & 96.0 & 100.00 & 0.0 & 3.04 & 4.9 & 100.0 & 79.0 & 99.99 & 0.0 & 3.22 & 12.5\\
 &  & ORACLE & 100.0 & 100.0 & 100.00 & 0.0 & 3.00 & 0.3 & 100.0 & 100.0 & 100.00 & 0.0 & 3.00 & 0.3\\
\addlinespace
 & 1000 & CPFR & 100.0 & 99.5 & 100.00 & 0.0 & 3.00 & 0.5 & 100.0 & 99.5 & 100.00 & 0.0 & 3.00 & 0.7\\
 &  & CPFR-BE & 100.0 & 99.0 & 100.00 & 0.0 & 3.01 & 0.5 & 100.0 & 96.5 & 100.00 & 0.0 & 3.04 & 0.8\\
 &  & NBC & 100.0 & 95.0 & 100.00 & 0.0 & 3.05 & 4.6 & 100.0 & 68.0 & 99.98 & 0.0 & 3.35 & 12.1\\
 &  & ORACLE & 100.0 & 99.0 & 100.00 & 0.0 & 3.01 & 0.3 & 100.0 & 99.0 & 100.00 & 0.0 & 3.01 & 0.3\\
\bottomrule
\end{tabular}
\end{table}

\begin{table}[htbp]
\centering\footnotesize\setlength{\tabcolsep}{3pt}\renewcommand{\arraystretch}{0.85}
\caption{Results for Simulation 2 (correlated measurement errors).}
\label{tab4.2}
\begin{tabular}{rrl rrrrrr rrrrrr}
\toprule
 & & & \multicolumn{6}{c}{$\sigma_V^2=0.3$} & \multicolumn{6}{c}{$\sigma_V^2=0.6$}\\
\cmidrule(lr){4-9}\cmidrule(lr){10-15}
$d$ & $n$ & Method & CP & CS & CZ & IZ & Size & RE & CP & CS & CZ & IZ & Size & RE\\
\midrule
500 & 200 & CPFR & 27.0 & 26.0 & 99.98 & 26.5 & 2.28 & 13.0 & 3.0 & 3.0 & 99.98 & 43.2 & 1.80 & 24.3\\
 &  & CPFR-BE & 52.5 & 50.5 & 99.98 & 17.0 & 2.57 & 9.2 & 19.5 & 18.0 & 99.97 & 31.7 & 2.20 & 19.2\\
 &  & NBC & 53.5 & 46.0 & 99.95 & 16.5 & 2.77 & 12.1 & 20.5 & 8.0 & 99.84 & 31.2 & 2.85 & 22.8\\
 &  & ORACLE & 82.5 & 79.5 & 99.99 & 6.0 & 2.88 & 3.8 & 82.5 & 79.5 & 99.99 & 6.0 & 2.88 & 3.8\\
\addlinespace
 & 400 & CPFR & 94.5 & 94.0 & 100.00 & 1.8 & 2.96 & 1.8 & 64.5 & 63.0 & 99.99 & 12.0 & 2.69 & 6.4\\
 &  & CPFR-BE & 95.5 & 93.0 & 99.99 & 1.5 & 2.98 & 1.7 & 78.5 & 69.5 & 99.97 & 7.2 & 2.94 & 5.7\\
 &  & NBC & 95.5 & 37.0 & 99.86 & 1.5 & 3.65 & 6.5 & 80.0 & 0.0 & 99.69 & 6.7 & 4.36 & 13.2\\
 &  & ORACLE & 100.0 & 99.0 & 100.00 & 0.0 & 3.01 & 0.6 & 100.0 & 99.0 & 100.00 & 0.0 & 3.01 & 0.6\\
\addlinespace
 & 800 & CPFR & 100.0 & 98.5 & 100.00 & 0.0 & 3.02 & 0.6 & 98.0 & 97.0 & 99.99 & 0.7 & 3.00 & 1.1\\
 &  & CPFR-BE & 100.0 & 99.5 & 100.00 & 0.0 & 3.00 & 0.5 & 99.0 & 92.0 & 99.98 & 0.3 & 3.08 & 1.1\\
 &  & NBC & 100.0 & 2.0 & 99.71 & 0.0 & 4.46 & 6.4 & 100.0 & 0.0 & 99.53 & 0.0 & 5.35 & 11.1\\
 &  & ORACLE & 100.0 & 99.0 & 100.00 & 0.0 & 3.01 & 0.3 & 100.0 & 99.0 & 100.00 & 0.0 & 3.01 & 0.3\\
\addlinespace
 & 1000 & CPFR & 100.0 & 99.5 & 100.00 & 0.0 & 3.00 & 0.5 & 98.5 & 97.0 & 99.99 & 0.5 & 3.03 & 1.1\\
 &  & CPFR-BE & 100.0 & 99.0 & 100.00 & 0.0 & 3.01 & 0.5 & 99.0 & 88.5 & 99.98 & 0.3 & 3.10 & 1.1\\
 &  & NBC & 100.0 & 0.0 & 99.65 & 0.0 & 4.73 & 6.4 & 100.0 & 0.0 & 99.47 & 0.0 & 5.65 & 10.9\\
 &  & ORACLE & 100.0 & 99.0 & 100.00 & 0.0 & 3.01 & 0.3 & 100.0 & 99.0 & 100.00 & 0.0 & 3.01 & 0.3\\
\addlinespace
2,000 & 200 & CPFR & 17.5 & 17.5 & 100.00 & 31.0 & 2.10 & 15.0 & 0.5 & 0.5 & 100.00 & 47.7 & 1.62 & 27.7\\
 &  & CPFR-BE & 41.5 & 41.0 & 100.00 & 22.2 & 2.42 & 11.5 & 17.0 & 16.5 & 99.99 & 35.0 & 2.10 & 19.7\\
 &  & NBC & 41.5 & 39.0 & 99.99 & 22.2 & 2.54 & 14.1 & 18.0 & 13.0 & 99.97 & 33.8 & 2.63 & 24.3\\
 &  & ORACLE & 72.5 & 71.0 & 100.00 & 9.2 & 2.77 & 4.8 & 72.5 & 71.0 & 100.00 & 9.2 & 2.77 & 4.8\\
\addlinespace
 & 400 & CPFR & 92.0 & 91.5 & 100.00 & 2.7 & 2.93 & 1.9 & 56.5 & 56.5 & 100.00 & 15.3 & 2.58 & 7.5\\
 &  & CPFR-BE & 94.0 & 94.0 & 100.00 & 2.0 & 2.94 & 1.7 & 73.0 & 69.0 & 100.00 & 9.2 & 2.81 & 5.2\\
 &  & NBC & 94.0 & 45.5 & 99.97 & 2.0 & 3.54 & 6.9 & 73.0 & 4.0 & 99.93 & 9.2 & 4.04 & 14.5\\
 &  & ORACLE & 99.5 & 97.0 & 100.00 & 0.2 & 3.02 & 0.8 & 99.5 & 97.0 & 100.00 & 0.2 & 3.02 & 0.8\\
\addlinespace
 & 800 & CPFR & 100.0 & 99.5 & 100.00 & 0.0 & 3.00 & 0.7 & 97.5 & 96.5 & 100.00 & 0.8 & 2.99 & 1.4\\
 &  & CPFR-BE & 100.0 & 98.0 & 100.00 & 0.0 & 3.02 & 0.7 & 98.0 & 88.0 & 99.99 & 0.7 & 3.10 & 1.8\\
 &  & NBC & 100.0 & 5.0 & 99.94 & 0.0 & 4.26 & 6.4 & 98.5 & 0.0 & 99.89 & 0.5 & 5.21 & 11.4\\
 &  & ORACLE & 100.0 & 98.5 & 100.00 & 0.0 & 3.02 & 0.4 & 100.0 & 98.5 & 100.00 & 0.0 & 3.02 & 0.4\\
\addlinespace
 & 1000 & CPFR & 100.0 & 100.0 & 100.00 & 0.0 & 3.00 & 0.4 & 99.0 & 97.0 & 100.00 & 0.3 & 3.02 & 0.8\\
 &  & CPFR-BE & 100.0 & 99.0 & 100.00 & 0.0 & 3.01 & 0.4 & 99.5 & 93.5 & 100.00 & 0.2 & 3.06 & 0.9\\
 &  & NBC & 100.0 & 0.0 & 99.92 & 0.0 & 4.52 & 6.5 & 100.0 & 0.0 & 99.88 & 0.0 & 5.49 & 11.1\\
 &  & ORACLE & 100.0 & 99.5 & 100.00 & 0.0 & 3.00 & 0.3 & 100.0 & 99.5 & 100.00 & 0.0 & 3.00 & 0.3\\
\bottomrule
\end{tabular}
\end{table}

\begin{table}[htbp]
\centering\footnotesize\setlength{\tabcolsep}{3pt}\renewcommand{\arraystretch}{0.85}
\caption{Results for Simulation 3 (covariates depending on $U$).}
\label{tab4.3}
\begin{tabular}{rrl rrrrrr rrrrrr}
\toprule
 & & & \multicolumn{6}{c}{$\sigma_V^2=0.3$} & \multicolumn{6}{c}{$\sigma_V^2=0.6$}\\
\cmidrule(lr){4-9}\cmidrule(lr){10-15}
$d$ & $n$ & Method & CP & CS & CZ & IZ & Size & RE & CP & CS & CZ & IZ & Size & RE\\
\midrule
500 & 200 & CPFR & 6.5 & 6.5 & 99.87 & 47.5 & 2.21 & 20.4 & 0.0 & 0.0 & 99.81 & 69.2 & 1.89 & 36.4\\
 &  & CPFR-BE & 28.5 & 26.5 & 99.84 & 34.3 & 2.77 & 15.2 & 8.5 & 7.0 & 99.69 & 54.8 & 2.89 & 27.0\\
 &  & NBC & 32.5 & 26.5 & 99.79 & 32.2 & 3.10 & 13.5 & 12.0 & 6.5 & 99.60 & 50.3 & 3.46 & 21.1\\
 &  & ORACLE & 67.0 & 65.0 & 99.97 & 11.5 & 2.83 & 4.9 & 67.0 & 65.0 & 99.97 & 11.5 & 2.83 & 4.9\\
\addlinespace
 & 400 & CPFR & 84.5 & 83.0 & 99.98 & 5.2 & 2.94 & 2.7 & 38.5 & 36.0 & 99.92 & 25.5 & 2.64 & 11.2\\
 &  & CPFR-BE & 91.5 & 74.5 & 99.95 & 2.8 & 3.17 & 2.6 & 63.0 & 31.0 & 99.81 & 14.3 & 3.50 & 8.4\\
 &  & NBC & 93.5 & 32.0 & 99.85 & 2.2 & 3.69 & 4.3 & 71.0 & 0.5 & 99.62 & 10.8 & 4.54 & 10.2\\
 &  & ORACLE & 99.5 & 99.0 & 100.00 & 0.2 & 3.00 & 0.6 & 99.5 & 99.0 & 100.00 & 0.2 & 3.00 & 0.6\\
\addlinespace
 & 800 & CPFR & 99.5 & 92.5 & 99.98 & 0.2 & 3.08 & 0.7 & 96.5 & 82.0 & 99.96 & 1.2 & 3.17 & 1.9\\
 &  & CPFR-BE & 100.0 & 76.5 & 99.95 & 0.0 & 3.23 & 1.0 & 98.0 & 36.0 & 99.86 & 0.7 & 3.70 & 2.6\\
 &  & NBC & 100.0 & 3.0 & 99.74 & 0.0 & 4.29 & 3.7 & 100.0 & 0.0 & 99.48 & 0.0 & 5.57 & 7.5\\
 &  & ORACLE & 100.0 & 100.0 & 100.00 & 0.0 & 3.00 & 0.3 & 100.0 & 100.0 & 100.00 & 0.0 & 3.00 & 0.3\\
\addlinespace
 & 1000 & CPFR & 100.0 & 96.0 & 99.99 & 0.0 & 3.05 & 0.5 & 99.5 & 87.0 & 99.97 & 0.2 & 3.16 & 1.2\\
 &  & CPFR-BE & 100.0 & 80.0 & 99.96 & 0.0 & 3.20 & 0.7 & 100.0 & 32.5 & 99.85 & 0.0 & 3.73 & 1.9\\
 &  & NBC & 100.0 & 1.5 & 99.69 & 0.0 & 4.52 & 3.6 & 100.0 & 0.0 & 99.39 & 0.0 & 6.04 & 7.5\\
 &  & ORACLE & 100.0 & 99.5 & 100.00 & 0.0 & 3.00 & 0.2 & 100.0 & 99.5 & 100.00 & 0.0 & 3.00 & 0.2\\
\addlinespace
2,000 & 200 & CPFR & 1.5 & 1.5 & 99.96 & 61.2 & 2.05 & 27.5 & 0.0 & 0.0 & 99.94 & 82.0 & 1.71 & 47.3\\
 &  & CPFR-BE & 11.5 & 11.5 & 99.93 & 53.7 & 2.69 & 23.7 & 1.5 & 1.5 & 99.90 & 71.0 & 2.83 & 34.8\\
 &  & NBC & 13.5 & 12.0 & 99.92 & 51.8 & 2.95 & 20.9 & 2.5 & 1.5 & 99.88 & 68.5 & 3.25 & 27.9\\
 &  & ORACLE & 44.5 & 41.5 & 99.99 & 20.7 & 2.63 & 8.2 & 44.5 & 41.5 & 99.99 & 20.7 & 2.63 & 8.2\\
\addlinespace
 & 400 & CPFR & 70.5 & 68.5 & 99.99 & 10.8 & 2.92 & 5.0 & 17.5 & 17.5 & 99.97 & 42.3 & 2.41 & 19.2\\
 &  & CPFR-BE & 78.5 & 62.0 & 99.98 & 7.5 & 3.19 & 4.3 & 40.0 & 12.0 & 99.93 & 26.8 & 3.63 & 13.7\\
 &  & NBC & 85.0 & 17.5 & 99.95 & 5.3 & 3.83 & 5.7 & 51.5 & 0.5 & 99.89 & 21.5 & 4.57 & 12.9\\
 &  & ORACLE & 100.0 & 100.0 & 100.00 & 0.0 & 3.00 & 0.6 & 100.0 & 100.0 & 100.00 & 0.0 & 3.00 & 0.6\\
\addlinespace
 & 800 & CPFR & 100.0 & 95.5 & 100.00 & 0.0 & 3.05 & 0.6 & 91.0 & 81.5 & 99.99 & 3.2 & 3.12 & 2.5\\
 &  & CPFR-BE & 100.0 & 70.5 & 99.99 & 0.0 & 3.29 & 1.2 & 98.5 & 22.5 & 99.95 & 0.7 & 3.90 & 3.3\\
 &  & NBC & 100.0 & 1.0 & 99.93 & 0.0 & 4.36 & 4.1 & 99.0 & 0.0 & 99.86 & 0.3 & 5.72 & 8.3\\
 &  & ORACLE & 100.0 & 100.0 & 100.00 & 0.0 & 3.00 & 0.3 & 100.0 & 100.0 & 100.00 & 0.0 & 3.00 & 0.3\\
\addlinespace
 & 1000 & CPFR & 100.0 & 95.5 & 100.00 & 0.0 & 3.04 & 0.5 & 99.5 & 87.0 & 99.99 & 0.2 & 3.15 & 1.3\\
 &  & CPFR-BE & 100.0 & 77.5 & 99.99 & 0.0 & 3.23 & 0.8 & 100.0 & 30.0 & 99.96 & 0.0 & 3.79 & 2.3\\
 &  & NBC & 100.0 & 1.0 & 99.93 & 0.0 & 4.49 & 3.8 & 100.0 & 0.0 & 99.85 & 0.0 & 5.99 & 7.9\\
 &  & ORACLE & 100.0 & 99.5 & 100.00 & 0.0 & 3.00 & 0.2 & 100.0 & 99.5 & 100.00 & 0.0 & 3.00 & 0.2\\
\bottomrule
\end{tabular}
\end{table}

\begin{table}[htbp]
\centering\footnotesize\setlength{\tabcolsep}{4pt}
\caption{Averages over all settings of Simulations 1--3.}
\label{tab4.4}
\begin{tabular}{lr rrrrrr}
\toprule
Method & $n$ & CP & CS & CZ & IZ & Size & RE\\
\midrule
CPFR-U & 200 & 35.4 & 0.0 & 99.10 & 32.8 & 8.69 & 205.3\\
 & 400 & 83.7 & 0.0 & 98.10 & 6.8 & 16.84 & 242.8\\
 & 800 & 99.3 & 0.0 & 95.65 & 0.2 & 34.78 & 316.5\\
 & 1000 & 99.8 & 0.0 & 94.24 & 0.1 & 44.76 & 341.2\\
\addlinespace
CPFR & 200 & 8.5 & 8.4 & 99.96 & 46.5 & 1.95 & 24.3\\
 & 400 & 67.4 & 66.7 & 99.99 & 12.8 & 2.75 & 6.3\\
 & 800 & 98.4 & 94.9 & 99.99 & 0.5 & 3.04 & 1.1\\
 & 1000 & 99.7 & 96.3 & 99.99 & 0.1 & 3.04 & 0.7\\
\addlinespace
CPFR-BE & 200 & 26.4 & 25.3 & 99.94 & 35.4 & 2.47 & 18.3\\
 & 400 & 81.2 & 71.8 & 99.97 & 7.0 & 3.08 & 4.5\\
 & 800 & 99.5 & 81.3 & 99.98 & 0.2 & 3.20 & 1.3\\
 & 1000 & 99.9 & 82.6 & 99.98 & 0.0 & 3.19 & 0.9\\
\addlinespace
NBC & 200 & 27.6 & 23.7 & 99.91 & 34.3 & 2.73 & 19.7\\
 & 400 & 83.8 & 40.8 & 99.89 & 6.0 & 3.68 & 9.4\\
 & 800 & 99.8 & 29.3 & 99.83 & 0.1 & 4.32 & 7.8\\
 & 1000 & 100.0 & 26.4 & 99.80 & 0.0 & 4.53 & 7.6\\
\addlinespace
ORACLE & 200 & 71.3 & 69.3 & 99.99 & 10.0 & 2.79 & 4.8\\
 & 400 & 99.8 & 98.8 & 100.00 & 0.1 & 3.01 & 0.7\\
 & 800 & 100.0 & 99.5 & 100.00 & 0.0 & 3.00 & 0.3\\
 & 1000 & 100.0 & 99.2 & 100.00 & 0.0 & 3.01 & 0.3\\
\bottomrule
\end{tabular}
\end{table}

\begin{table}[htbp]
\centering\footnotesize\setlength{\tabcolsep}{3.4pt}
\caption{Results with $\bSig_V$ estimated from two replicates.}
\label{tab4.5}
\begin{tabular}{rrr r rrr rrr rrr rrr}
\toprule
 & & & & \multicolumn{3}{c}{CPFR, known $\bSig_V$} & \multicolumn{3}{c}{CPFR, estimated} & \multicolumn{3}{c}{CPFR-BE, estimated} & \multicolumn{3}{c}{NBC}\\
\cmidrule(lr){5-7}\cmidrule(lr){8-10}\cmidrule(lr){11-13}\cmidrule(lr){14-16}
Sim. & $n$ & $\sigma_V^2$ & Err & CP & CS & RE & CP & CS & RE & CP & CS & RE & CP & CS & RE\\
\midrule
1 & 200 & 0.3 & 0.12 & 15.0 & 15.0 & 16.7 & 13.5 & 13.5 & 17.3 & 39.0 & 38.5 & 11.9 & 39.5 & 39.0 & 14.3\\
 &  & 0.6 & 0.24 & 0.0 & 0.0 & 29.3 & 0.0 & 0.0 & 31.0 & 17.0 & 17.0 & 21.9 & 19.0 & 19.0 & 27.7\\
 & 400 & 0.3 & 0.08 & 88.0 & 87.5 & 2.6 & 86.0 & 86.0 & 2.9 & 96.5 & 94.5 & 1.8 & 96.5 & 94.5 & 5.4\\
 &  & 0.6 & 0.16 & 51.5 & 51.5 & 8.3 & 53.5 & 53.0 & 8.7 & 86.0 & 83.0 & 4.0 & 86.0 & 82.5 & 13.9\\
 & 800 & 0.3 & 0.06 & 100.0 & 99.5 & 0.6 & 100.0 & 98.5 & 0.7 & 100.0 & 99.0 & 0.7 & 100.0 & 95.0 & 4.7\\
 &  & 0.6 & 0.12 & 98.5 & 97.0 & 1.2 & 98.5 & 96.0 & 1.5 & 99.5 & 94.5 & 1.3 & 99.5 & 78.0 & 12.2\\
 & 1000 & 0.3 & 0.05 & 100.0 & 99.5 & 0.5 & 100.0 & 99.5 & 0.5 & 100.0 & 99.5 & 0.5 & 100.0 & 93.5 & 4.7\\
 &  & 0.6 & 0.10 & 99.5 & 99.5 & 0.7 & 99.5 & 94.5 & 1.2 & 100.0 & 97.5 & 0.9 & 100.0 & 70.5 & 12.2\\
\addlinespace
2 & 200 & 0.3 & 0.12 & 18.0 & 18.0 & 15.3 & 17.5 & 17.5 & 15.9 & 42.5 & 42.5 & 10.9 & 42.5 & 41.5 & 13.6\\
 &  & 0.6 & 0.24 & 0.0 & 0.0 & 27.2 & 0.0 & 0.0 & 29.1 & 15.0 & 14.5 & 23.3 & 16.0 & 9.5 & 25.2\\
 & 400 & 0.3 & 0.08 & 87.5 & 87.0 & 2.7 & 88.5 & 87.5 & 2.7 & 92.0 & 91.0 & 2.2 & 92.0 & 53.5 & 6.9\\
 &  & 0.6 & 0.17 & 52.5 & 51.0 & 8.3 & 51.0 & 50.0 & 9.4 & 66.0 & 57.5 & 8.4 & 68.5 & 2.5 & 14.5\\
 & 800 & 0.3 & 0.06 & 100.0 & 100.0 & 0.6 & 100.0 & 100.0 & 0.6 & 100.0 & 100.0 & 0.6 & 100.0 & 4.0 & 6.3\\
 &  & 0.6 & 0.11 & 96.5 & 96.0 & 1.3 & 96.0 & 89.5 & 3.1 & 98.0 & 84.0 & 1.9 & 99.0 & 0.0 & 11.4\\
 & 1000 & 0.3 & 0.05 & 100.0 & 99.0 & 0.5 & 100.0 & 97.0 & 0.6 & 100.0 & 99.0 & 0.5 & 100.0 & 0.0 & 6.3\\
 &  & 0.6 & 0.10 & 100.0 & 97.5 & 0.9 & 99.0 & 90.5 & 2.8 & 100.0 & 82.0 & 1.9 & 100.0 & 0.0 & 10.9\\
\addlinespace
3 & 200 & 0.3 & 0.12 & 1.5 & 1.5 & 28.4 & 2.0 & 2.0 & 30.6 & 8.5 & 8.5 & 24.1 & 13.5 & 9.5 & 19.6\\
 &  & 0.6 & 0.24 & 0.0 & 0.0 & 51.9 & 0.0 & 0.0 & 61.0 & 2.0 & 1.5 & 38.5 & 3.5 & 2.5 & 27.7\\
 & 400 & 0.3 & 0.08 & 66.5 & 63.0 & 5.8 & 63.0 & 60.0 & 6.6 & 71.5 & 55.0 & 5.6 & 82.5 & 16.5 & 6.2\\
 &  & 0.6 & 0.16 & 17.5 & 17.5 & 20.4 & 11.5 & 11.5 & 25.3 & 36.5 & 14.5 & 14.9 & 46.5 & 0.5 & 13.7\\
 & 800 & 0.3 & 0.06 & 100.0 & 96.0 & 0.7 & 99.5 & 95.0 & 0.8 & 99.5 & 68.5 & 1.3 & 100.0 & 3.0 & 4.0\\
 &  & 0.6 & 0.12 & 89.5 & 80.0 & 2.7 & 83.0 & 57.5 & 5.7 & 93.5 & 20.5 & 4.0 & 97.5 & 0.0 & 8.2\\
 & 1000 & 0.3 & 0.05 & 100.0 & 94.0 & 0.6 & 100.0 & 91.5 & 0.7 & 100.0 & 76.5 & 0.9 & 100.0 & 0.0 & 3.8\\
 &  & 0.6 & 0.10 & 98.5 & 82.0 & 1.7 & 95.5 & 58.5 & 4.7 & 98.5 & 25.5 & 2.8 & 100.0 & 0.0 & 7.8\\
\bottomrule
\end{tabular}
\end{table}

\begin{table}[htbp]
\centering\footnotesize\setlength{\tabcolsep}{3.4pt}
\caption{Sensitivity of CPFR to the tuning constants.}
\label{tab4.6}
\begin{tabular}{rl rrr rrr rrr}
\toprule
 & & \multicolumn{3}{c}{Simulation 1} & \multicolumn{3}{c}{Simulation 2} & \multicolumn{3}{c}{Simulation 3}\\
\cmidrule(lr){3-5}\cmidrule(lr){6-8}\cmidrule(lr){9-11}
$n$ & Setting & CP & CS & RE & CP & CS & RE & CP & CS & RE\\
\midrule
200 & default & 0.0 & 0.0 & 29.0 & 1.0 & 1.0 & 27.5 & 0.0 & 0.0 & 49.0\\
 & $c_0=0.10$ & 0.0 & 0.0 & 29.0 & 1.0 & 1.0 & 27.5 & 0.0 & 0.0 & 48.8\\
 & $c_0=0.50$ & 0.0 & 0.0 & 29.0 & 1.0 & 1.0 & 27.5 & 0.0 & 0.0 & 48.8\\
 & $c_1=0.15$ & 0.0 & 0.0 & 29.0 & 1.0 & 1.0 & 27.5 & 0.0 & 0.0 & 49.1\\
 & $c_1=0.50$ & 0.0 & 0.0 & 29.0 & 1.0 & 1.0 & 27.5 & 0.0 & 0.0 & 47.5\\
 & $c_h=0.3$ & 0.0 & 0.0 & 29.2 & 0.0 & 0.0 & 25.9 & 0.0 & 0.0 & 49.0\\
 & $c_h=0.8$ & 0.0 & 0.0 & 27.5 & 0.0 & 0.0 & 27.9 & 0.0 & 0.0 & 49.0\\
\addlinespace
400 & default & 52.0 & 52.0 & 7.9 & 51.0 & 51.0 & 8.7 & 11.0 & 11.0 & 19.7\\
 & $c_0=0.10$ & 52.0 & 52.0 & 7.9 & 51.0 & 51.0 & 8.7 & 11.0 & 11.0 & 19.7\\
 & $c_0=0.50$ & 52.0 & 52.0 & 7.9 & 51.0 & 51.0 & 8.7 & 12.0 & 12.0 & 19.8\\
 & $c_1=0.15$ & 52.0 & 52.0 & 7.9 & 51.0 & 51.0 & 9.0 & 11.0 & 11.0 & 22.7\\
 & $c_1=0.50$ & 52.0 & 52.0 & 7.9 & 51.0 & 51.0 & 8.7 & 13.0 & 13.0 & 18.9\\
 & $c_h=0.3$ & 52.0 & 52.0 & 7.8 & 49.0 & 49.0 & 8.9 & 15.0 & 15.0 & 19.1\\
 & $c_h=0.8$ & 53.0 & 53.0 & 7.8 & 49.0 & 49.0 & 8.9 & 13.0 & 13.0 & 19.4\\
\bottomrule
\end{tabular}
\end{table}

%% =====================================================================
\section{Real data analysis}\label{sec5}
%% =====================================================================

 We illustrate the proposed procedures with the bone mineral density (BMD) data of \cite{Reppe2010}, which were also analysed by \cite{NghiemEtAl2023} under a linear errors in variables model. The data consist of Affymetrix HG-U133 Plus 2.0 gene expression profiles of transiliac bone biopsies and the total hip T-score of $n=84$ postmenopausal Norwegian women aged between $49.7$ and $86.1$ years, and are available from the ArrayExpress repository under accession number E-MEXP-1618. Since bone mass declines with age after menopause, the age of a woman is a natural covariate whose effect need not be linear, and it is measured without error. We take the hip T-score as the response $Y$, age, rescaled to $[0,1]$, as the covariate $U$, and the gene expression levels as the error-prone covariates $\bX$ in model \eqref{eq2.1}.

\begin{figure}[htbp]
 \centering
 \includegraphics[width=0.7\textwidth]{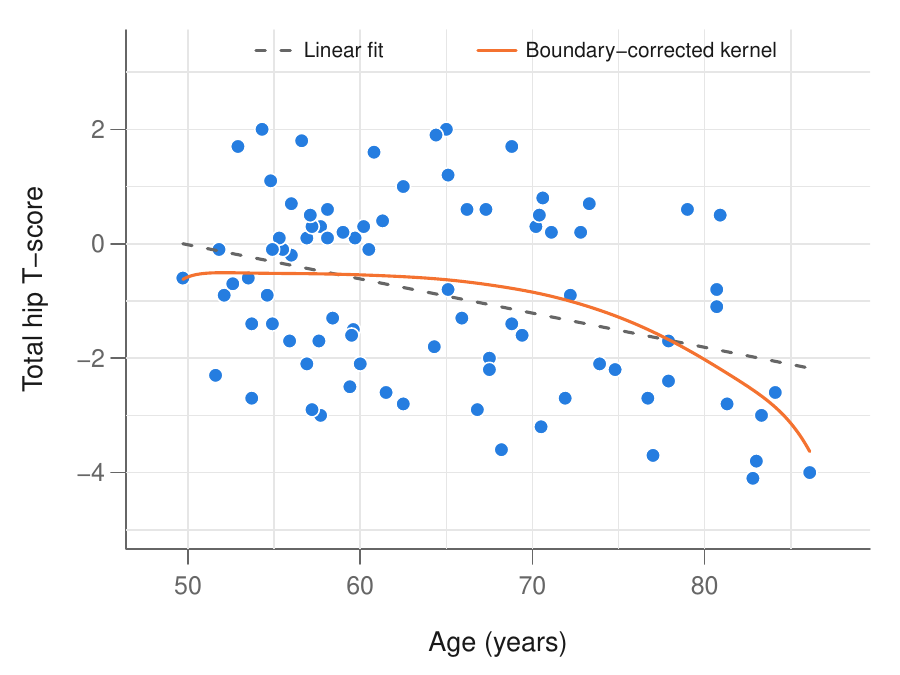}
 \caption{Total hip T-score against age for the $84$ women in the BMD data, with the least squares line (dashed) and a boundary-corrected kernel fit with leave-one-out CV bandwidth (solid).}
 \label{fig5.1}
 \end{figure}

 Each gene on the array is measured by a probe set consisting of several probe pairs, which provides the replication needed to estimate the measurement error. Following \cite{NghiemEtAl2023}, we fitted the Bayesian hierarchical model of \cite{Hein2005} separately to the probe-level data of each array, took the posterior mean $\widehat W_{ij}$ of the log expression level of probe set $j$ in woman $i$ as the surrogate, and used its posterior variance as the measurement error variance. For each probe set, the surrogates were standardized as $Z_{ij}=(\widehat W_{ij}-\overline W_j)/s_j$, where $\overline W_j$ and $s_j^2$ are the sample mean and variance of $\widehat W_{1j},\ldots,\widehat W_{nj}$, and $\bSig_V$ was taken to be diagonal with entries $\hat\sigma^2_{u,j}/s_j^2$, where $\hat\sigma^2_{u,j}$ is the posterior variance averaged over the $84$ women. To reduce the computational cost of the Markov chain Monte Carlo fits, we first retained the $10{,}000$ of the $54{,}675$ probe sets with the largest between-subject variability, and then, as in \cite{SorensenEtAl2015} and \cite{NghiemEtAl2023}, kept the probe sets whose estimated measurement error variance is smaller than their between-subject variability, that is, $\hat\sigma^2_{u,j}<0.5s_j^2$. This leaves $d=9{,}912$ probe sets, so that $d$ is more than $100$ times the sample size. The estimated reliability ratios $1-\hat\sigma^2_{u,j}/s_j^2$ range from $0.50$ to $0.999$ with median $0.91$, so the measurement error is moderate on average but substantial for a sizeable proportion of the probe sets. The hip T-score has mean $-0.89$ and standard deviation $1.61$, and its correlation with age is $-0.36$; Figure \ref{fig5.1} shows that the T-score declines with age, most steeply after about $70$ years. Moreover, $62$ probe sets have an absolute correlation larger than $0.3$ with age, so that adjusting the surrogates for age is not negligible.

 We applied CPFR, CPFR-BE and NBC with the settings of Section \ref{sec4}, that is, the triweight kernel with the boundary correction of Appendix \ref{secA}, $h=0.5n^{-1/5}=0.206$, path length $L=\lfloor n/\log n\rfloor=18$, and $\tau_0$ and $\tau_1$ equal to $0.25$ and $0.3$ times the median of the diagonal entries of $\hGam$. The calibration factor is $\hat\phi_0=1.087$. The corrected path took $4$ corrected steps before the safeguard switched it to the naive mode, which is in line with the numbers observed in the simulations for small $n$.

 The three procedures select the same two probe sets, 223869\_at, which maps to the gene \textit{SOST}, and 225688\_s\_at, which maps to \textit{PHLDB2}. \textit{SOST} encodes sclerostin, an osteocyte-secreted inhibitor of Wnt signalling and bone formation, and it is the strongest signal in these data: its correlation with the profiled response is $0.50$, and it ranks first under both the naive and the corrected marginal criteria. \cite{Reppe2010} reported a set of eight transcripts associated with hip BMD in these data, and noted that \textit{SOST} was the only one previously associated with BMD. However, \textit{PHLDB2} is not in their set. Table \ref{tab5.1} reports the estimated coefficients. The corrected estimates are larger in absolute value than the least squares estimates on the profiled surrogates, by $5\%$ for \textit{SOST}, whose estimated reliability ratio is $0.98$, and by $15\%$ for \textit{PHLDB2}, whose reliability ratio is $0.88$. These differences are close to the attenuation factors $1/0.98$ and $1/0.88$ that would be expected if the two probe sets were uncorrelated, which illustrates that the naive estimates are attenuated by the measurement error. The two probe sets explain $44\%$ of the variance of the profiled response.

 \begin{table}[htbp]
 \centering\footnotesize
 \caption{Selected probe sets and estimated coefficients in the BMD data.}
 \label{tab5.1}
 \begin{tabular}{llcccc}
 \toprule
 Probe set & Gene & Reliability ratio & CPFR & CPFR-BE & NBC\\
 \midrule
 223869\_at & \textit{SOST} & 0.98 & $1.034$ & $1.034$ & $0.984$\\
 225688\_s\_at & \textit{PHLDB2} & 0.88 & $-0.781$ & $-0.781$ & $-0.682$\\
 \bottomrule
 \end{tabular}
 \end{table}

 To assess the stability of the selection, we applied the three procedures to $200$ random subsamples of size $67=\lfloor0.8n\rfloor$ and to the full data with the bandwidth constants $c_h\in\{0.3,0.8\}$. \textit{SOST} is the most frequently selected gene by all three procedures, but its selection frequency is $75.5\%$ for NBC and CPFR-BE and only $31.0\%$ for CPFR, and \textit{PHLDB2} is selected in $12.5\%$ of the subsamples by NBC and CPFR-BE. With $c_h=0.8$, all three procedures select \textit{SOST} only, and with $c_h=0.3$, CPFR selects \textit{SOST} only while NBC and CPFR-BE select both probe sets. \textit{PHLDB2} is therefore a weaker finding than \textit{SOST}. Of the other transcripts reported by \cite{Reppe2010}, probe sets for \textit{NIPSNAP3B}, \textit{ACSL3}, \textit{ABCA8}, \textit{DKK1} and \textit{DLEU2} are among the $9{,}912$ probe sets, and none of them is selected by any procedure. Their best marginal ranks are $379$, $632$, $1{,}054$, $3{,}007$ and $4{,}390$ under the naive criterion. The correction moves \textit{NIPSNAP3B}, \textit{ACSL3} and \textit{DKK1} up, to ranks $332$, $594$ and $2{,}664$. Their set was obtained from marginal correlations with the T-score without adjustment for age, so the two analyses address different questions. The lower stability of CPFR reflects the behavior seen in the simulations for small $n$. In the subsamples, CPFR frequently starts with probe sets of low reliability, such as 221551\_x\_at (\textit{ST6GALNAC4}) with reliability ratio $0.64$. The correction raises the first-step decrement of such probe sets, which moves 221551\_x\_at from rank $8$ under the naive criterion to rank $2$ under the corrected criterion in the full data; with $n=67$ the corrected decrements of such probe sets are noisy, and the calibrated penalty then stops the path after one step. CPFR-BE coincides with NBC in all subsamples, because the naive candidate models contain at most two probe sets and the corrected backward elimination does not remove any of them.

 For comparison, we applied the two-stage procedures of \cite{NghiemEtAl2023}, in which the corrected sure independence screening (SISc) or the corrected penalized marginal screening with forward selection (PMSc$_{\rm FS}$) retains $19$ probe sets, as in their analysis, and the corrected lasso is then fitted to the retained probe sets. We omitted the side constraint of the corrected lasso, made the corrected Gram matrix of the retained probe sets positive semidefinite by truncating its eigenvalues when necessary, and chose the tuning parameter by corrected fivefold cross-validation. Without age adjustment, which corresponds to their linear model, the PMSc$_{\rm FS}$-corrected lasso selects $8$ probe sets, the SISc-corrected lasso $18$ and the naive SIS-lasso $11$; after profiling out age they select $14$, $14$ and $7$ probe sets. \textit{SOST} is selected by every procedure considered, which makes it the most robust finding in this example. The retained sets of the SISc-based procedures are dominated by probe sets of lower reliability, such as 231045\_x\_at (\textit{SELENOH}) and 221551\_x\_at (\textit{ST6GALNAC4}). The SISc-corrected lasso without age adjustment produces coefficients as large as $69.5$ and $-52.9$ on the standardized surrogates. The reason is that SISc ranks the probe sets by $\tilde\beta_j=\sum_iZ_{ij}Y_i/(\sum_iZ_{ij}^2-n\hat\sigma_{V,jj})$, whose denominator is small for probe sets of low reliability, so the retained set is dominated by such probe sets and its corrected Gram matrix is nearly singular. In CPFR, the corrected decrement of a candidate is computed only while the corrected Gram matrix of the current model is well conditioned, which prevents this behavior.

 Since the true model is unknown, we also carried out a semi-synthetic study that keeps the real design. The standardized surrogates $\bm Z$ of the $84$ women were treated as the true covariates $\bX$, and the ages were used as $U$. In each of $100$ replications, three active probe sets were drawn at random from the $1{,}484$ probe sets whose largest absolute correlation with any other probe set is below $0.7$, so that the true model is identifiable, and the response was generated as $Y_i=\bX_{i\cT}^T\bbt_{\cT}+g(U_i)+\vep_i$ with $\bbt_{\cT}=(1.5,-1.2,1)^T$, $g$ the boundary-corrected kernel estimate of the age effect on the hip T-score, with the bandwidth $h=1.28$ on the rescaled age selected by the leave-one-out cross validation, and $\vep_i\sim N(0,1)$. Surrogates were generated as $\bZ_i=\bX_i+\bV_i$ with $\bV_i\sim N(\bm0,\bSig_V)$, where $\bSig_V$ equals the estimate $\hat\bSig_V$ obtained above, twice this estimate, or $0.2\bI_d$. The dimension is therefore $d=9{,}912$ with $n=84$, and the covariates have the strong and heterogeneous correlation of real expression data. Table \ref{tab5.2} reports the results, including the SISc-corrected lasso applied to the profiled data.

\begin{table}[htbp]
 \centering\footnotesize\setlength{\tabcolsep}{3pt}
 \caption{Semi-synthetic study based on the BMD design ($n=84$, $d=9{,}912$, 100 replications).}
 \label{tab5.2}
 \begin{tabular}{l rrrrr rrrrr rrrrr}
 \toprule
 & \multicolumn{5}{c}{$\bSig_V=\hat\bSig_V$} & \multicolumn{5}{c}{$\bSig_V=2\hat\bSig_V$} & \multicolumn{5}{c}{$\bSig_V=0.2\bI_d$}\\
 \cmidrule(lr){2-6}\cmidrule(lr){7-11}\cmidrule(lr){12-16}
 Method & TP & CP & CS & Size & Err & TP & CP & CS & Size & Err & TP & CP & CS & Size & Err\\
 \midrule
 CPFR & 1.32 & 12 & 12 & 1.73 & 1.58 & 0.74 & 0 & 0 & 1.13 & 1.97 & 1.05 & 0 & 0 & 1.39 & 1.75\\
 CPFR-BE & \textbf{1.79} & \textbf{45} & \textbf{43} & 2.32 & \textbf{1.28} & 1.14 & \textbf{14} & \textbf{14} & 1.89 & 1.83 & \textbf{1.73} & \textbf{39} & \textbf{35} & 2.26 & 1.33\\
 NBC & \textbf{1.79} & \textbf{45} & 37 & 2.41 & 1.30 & 1.14 & \textbf{14} & \textbf{14} & 1.90 & \textbf{1.77} & \textbf{1.73} & \textbf{39} & 31 & 2.30 & \textbf{1.32}\\
 SISc-CL & 1.41 & 4 & 0 & 7.96 & 1.71 & \textbf{1.19} & 2 & 0 & 7.36 & 2.09 & 1.32 & 3 & 0 & 7.31 & 2.67\\
 \bottomrule
 \end{tabular}

 \smallskip
 \begin{minipage}{0.95\textwidth}\footnotesize
 TP, average number of active probe sets selected; CP and CS, coverage probability and correct selection (\%); Size, average model size; Err, average of $\|\hat\bbt-\bbt\|$. SISc-CL, SISc screening followed by the corrected lasso of \cite{NghiemEtAl2023}.
 \end{minipage}
 \end{table}

 With the estimated measurement error, CPFR-BE has the highest correct selection rate, $43\%$ against $37\%$ for NBC, with the same coverage and slightly smaller models. When $\bSig_V=0.2\bI_d$ the two procedures again have the same coverage, and the CS is $35\%$ against $31\%$. When the measurement error is doubled, all procedures lose most of their power. CPFR is conservative at this sample size, which agrees with the simulations in Section \ref{sec4}. Its calibrated penalty is large relative to the signal when $n=84$, and it rarely reaches the third active probe set. The SISc-corrected lasso never selects the true model, it retains about eight probe sets, and its estimation error is larger and occasionally very large, for the reason given above. Among the procedures based on profiling, CPFR-BE is therefore the most reliable choice for data of this size, while CPFR is preferable only for larger samples.

 In summary, the analysis identifies \textit{SOST}, the best-established BMD gene in these data, as strongly and stably associated with the hip T-score after adjusting for age, and \textit{PHLDB2} with weaker support. The corrected estimates are less attenuated than the naive ones. On these data the effect of age is close to linear (Figure \ref{fig5.1}); in fact, a boundary-corrected kernel smoothing on age does not improve significantly on a linear age effect, and RSS on the surrogates without adjusting for age selects the same two probe sets. The partially linear model therefore leads to the same selection as a linear model in this example, while protecting against misspecification of the age effect. Compared with the two-stage procedures of \cite{NghiemEtAl2023}, the forward procedures select much smaller models that contain \textit{SOST}, and the semi-synthetic study on the same design shows that CPFR-BE improves on the naive procedure and on the SISc-corrected lasso in correct selection.

%% =====================================================================
\section{Discussion}\label{sec6}
%% =====================================================================

 We have proposed a corrected profiled RSS for ultrahigh dimensional partially linear models in which the linear covariates are measured with error. The method combines leave-one-out profiling with a boundary-corrected kernel and a bias-corrected Gram matrix. Our theory provides screening consistency and sure screening of the calibrated corrected EBIC. With $\bSig_V=0$, our results also give a rigorous theory for profiled RSS without measurement error under non-normal errors that may depend on the covariates.

 Our simulations show that two finite-sample devices are needed to turn the asymptotic theory into a practical procedure, including a safeguard that stops the corrected steps once the corrected Gram matrix becomes ill conditioned, and a calibration of the EBIC penalty to the larger noise level of the corrected criterion. Neither device affects the asymptotic results, and with both the method approaches the oracle as $n$ grows, whereas the naive method remains inconsistent.

 We emphasize the boundary of our claims. The theory establishes screening consistency of the solution path and the sure screening property of the calibrated corrected EBIC, that is, $\P(\cT\subseteq\hcM)\to1$; it does not establish $\P(\hcM=\cT)\to1$. For CPFR-BE we established screening consistency conditionally on the naive first stage retaining all relevant predictors, as claimed in Theorem \ref{thm3.45}.

 Several questions remain open. First, the calibrated corrected EBIC is conservative in small samples, where CPFR-BE performs better. The screening consistency of CPFR-BE requires conditions under which the naive first stage retains all relevant predictors which remain open. A data-driven choice of the calibration factor that adapts to the sample size would also be useful. Second, other sources of information on $\bSig_V$, such as validation data, instrumental variables or structural assumptions like a diagonal or banded $\bSig_V$, require a separate analysis. Third, the measurement error is assumed to be additive and independent of $(\bX,U,\vep)$; heteroscedastic or multiplicative errors and errors in $U$ lead to different corrections. Finally, the results in Section \ref{sec4} are not sensitive to moderate changes of the bandwidth and the thresholds, but a data-driven bandwidth adapted to screening, as well as extensions to varying coefficient and single-index partially linear models, deserve further study.\vskip 0.1in 

%% =====================================================================

\noindent {\it Acknowledgement:} No AI tools were used in developing any of the theoretical arguments presented in this paper. Claude Opus 5.5 was used solely to assist with the simulation studies and the acquisition, cleaning, and subsequent analysis of the BMD data. All simulation results were independently verified using R programs developed by the authors. \vskip 0.1in

\section*{Appendix}

  This section contains a construction of boundary-corrected kernel satisfying all the required regularity conditions in \ref{C3}, and all the proofs of theoretical results in Section \ref{sec3}.

\appendix
%% Appendix numbering: sections A, B, C, D; results and equations A.1, B.2, ...
\renewcommand{\thesection}{\Alph{section}}
\renewcommand{\thesubsection}{\Alph{section}.\arabic{subsection}}
\renewcommand{\thethm}{\Alph{section}.\arabic{thm}}
\renewcommand{\theequation}{\Alph{section}.\arabic{equation}}
\renewcommand{\thetable}{\Alph{section}.\arabic{table}}

\renewcommand{\thefigure}{\Alph{section}.\arabic{figure}}
%% =====================================================================

\section{A boundary-corrected kernel}\label{secA}

 Let $K(v)=\frac{35}{32}(1-v^2)^3\mathbf 1\{|v|\leq1\}$ be the triweight kernel, $0<h\leq1/2$, and for $u\in[0,1]$ let
 $$
   J_{u,h}=\Big[-\frac uh,\frac{1-u}h\Big]\cap[-1,1],\qquad \br(z)=(1,z)^T,\qquad
   M_{u,h}=\int_{J_{u,h}}\br(z)\br(z)^TK(z)\,dz .
 $$
 Since at least one of $u$ and $1-u$ is at least $1/2\geq h$, $J_{u,h}$ contains $[0,1]$ or $[-1,0]$. Because $K\geq0$, $M_{u,h}-M_+$ or $M_{u,h}-M_-$ is positive semidefinite, where
 $$
   M_+=\int_0^1\br(z)\br(z)^TK(z)\,dz=\begin{pmatrix}1/2&35/256\\ 35/256&1/18\end{pmatrix},$$$$
   M_-=\int_{-1}^0\br(z)\br(z)^TK(z)\,dz=\begin{pmatrix}1/2&-35/256\\ -35/256&1/18\end{pmatrix},
 $$
 and $\det(M_\pm)>0$. Hence there is $c>0$ with
   \begin{equation}\label{eqA.1}
     \inf_{u\in[0,1],\,0<h\leq1/2}\lamdmin(M_{u,h})\geq c .
   \end{equation}
 Define
 $$
   K_{h,u}(x)=\frac{\mathbf 1\{x\in[0,1]\}}{h}\,\be_1^TM_{u,h}^{-1}\br\Big(\frac{x-u}{h}\Big)K\Big(\frac{x-u}{h}\Big),\qquad \be_1=(1,0)^T .
 $$
 To verify (C3.1)--(C3.2) note that with $z=(x-u)/h$, we have
 $$
   \int_0^1K_{h,u}(x)\,dx=\be_1^TM_{u,h}^{-1}M_{u,h}\be_1=1,\qquad
   \int_0^1(x-u)K_{h,u}(x)\,dx=h\,\be_1^TM_{u,h}^{-1}M_{u,h}\be_2=0,
 $$
 where $\be_2=(0,1)^T$. If $u\in[h,1-h]$, then $J_{u,h}=[-1,1]$, $M_{u,h}=\mathrm{diag}(1,1/9)$ and $K_{h,u}(x)=K_h(x-u)$.
 The Verification of (C3.3) and the last part of (C3.1) can be conducted as follows. By \eqref{eqA.1} and the boundedness of $\br$ and $K$ on $[-1,1]$, $|K_{h,u}(x)|\leq Ch^{-1}\mathbf 1\{|x-u|\leq h\}$ uniformly in $(u,h)$. Consequently $\int_0^1|K_{h,u}(x)|\,dx\leq C$, $\int_0^1(x-u)^2|K_{h,u}(x)|\,dx\leq Ch^2$, and $\int_0^1|K_{h,u}(v)|f(u)\,du\leq 2C\fmax$.

\section{Auxiliary inequalities and lemmas}\label{secB}

  The classic Bernstein inequality and a block Hanson--Wright concentration inequality will be frequently used in the proofs of the main theorems. For the sake of completeness, these two inequalities are reproduced or proved here. This section also includes some preparatory lemmas related to the random parts in the screening utility functions.

 \begin{lem}[Hoeffding inequality]\label{lemB.0}
  Let $W_1,\ldots,W_n$ be independent and sub-Gaussian variables with parameter $\rho$ and $\E W_i=0$. Then for constants $c_1, \ldots, c_n$ and every $\theta>0$,
  $$\P\left(\left|\sum_{i=1}^nc_iW_i\right|\geq\theta\right)\leq 2\exp\left\{-\theta^2\Big/\left(2\rho^2\sum_{i=1}^nc_i^2\right)\right\}.$$
 \end{lem}

 \begin{lem}[Bernstein inequality]\label{lemB.1}
  Let $W_1,\ldots,W_n$ be independent with $\E W_i=0$, $|W_i|\leq b$ almost surely and $v=n^{-1}\sum_{i=1}^n\mathrm{Var}(W_i)$. Then for every $\theta>0$,
  $\P(|\bar W_n|\geq\theta)\leq2\exp\{-n\theta^2/(2v+2b\theta/3)\}$. If instead $W_1,\ldots,W_n$ are independent and centered with $\psi_1$-norms at most $b$, then there is a universal constant $c>0$ such that, for every $\theta>0$, $\P(|\bar W_n|\geq\theta)\leq2\exp[-cn\min\{\theta^2/b^2,\theta/b\}]$.
 \end{lem}

 The second part of Lemma \ref{lemB.1} is the Bernstein inequality for sub-exponential variables; see Theorem 2.8.1 in \cite{Vershynin2018}. The next lemma is a Hanson--Wright inequality for quadratic forms in independent random blocks whose coordinates may be dependent within each block.

 \begin{lem}[Block Hanson--Wright inequality]\label{lemB.2}
  Let $\bxi_1,\ldots,\bxi_n\in\R^p$ be independent, mean-zero random vectors such that $\E\exp(\bm a^T\bxi_i)\leq\exp(\lambda^2\|\bm a\|^2/2)$ for all $\bm a\in\R^p$ and some $\lambda>0$. Let $B=(B_{il})_{i,l=1}^n$ be a symmetric block matrix with $p\times p$ blocks and $B_{ii}=0$, and let $\bxi=(\bxi_1^T,\ldots,\bxi_n^T)^T$. Then, for every $t>0$,
  $$
    \P\left(|\bxi^TB\bxi|\geq t\right)\leq2\exp\left[-\frac1{48}\min\left\{\frac{t^2}{\lambda^4\|B\|_F^2},\frac{t}{\lambda^2\|B\|_2}\right\}\right].
  $$
 \end{lem}

 The proof adapts the decoupling and Gaussian-comparison argument of \cite{Rudelson2013}; see also \citet[Exercise~6.2.7]{Vershynin2018} for a version for quadratic forms $\sum_{i,l}a_{il}\langle\bxi_i,\bxi_l\rangle$ in independent sub-Gaussian random vectors, and \cite{Adamczak2015} for Hanson--Wright inequalities for random vectors with dependent coordinates. Lemma \ref{lemB.2} is a direct adaptation of these arguments to general block matrices and is included for completeness and with explicit constants. It is needed because in our application the coordinates within each block are dependent, and only independence across blocks is available.

 \begin{proof}  Let $C$ be a deterministic $m\times np$ matrix and $s\geq0$ with $2\lambda^2s\|C\|_2^2<1$. Let $\bm G\sim N(\bm0,\bI_m)$ be independent of $\bxi$. By Fubini's theorem and the independence of the blocks,
 $$
   \E e^{s\|C\bxi\|^2}=\E\big\{\E\big(e^{\sqrt{2s}\bm G^TC\bxi}|\bm G\big)\big\}\leq\E e^{\lambda^2s\|C^T\bm G\|^2}=\prod_{k=1}^{r}(1-2\lambda^2s\sigma_k^2)^{-1/2},
 $$
 where $\sigma_1^2,\ldots,\sigma_r^2$ are the nonzero eigenvalues of $CC^T$. Using $-\log(1-y)\leq y/(1-y_0)$ for $0\leq y\leq y_0<1$ with $y_0=2\lambda^2s\|C\|_2^2$,
   \begin{equation}\label{eqB.1}
     \E e^{s\|C\bxi\|^2}\leq\exp\left\{\frac{\lambda^2s\|C\|_F^2}{1-2\lambda^2s\|C\|_2^2}\right\}.
   \end{equation}

 Let $T_1,\ldots,T_n$ be i.i.d.\ Bernoulli$(1/2)$, independent of $\bxi$, and $I_T=\{i:T_i=1\}$. For $S=\bxi^TB\bxi=\sum_{i\neq l}\bxi_i^TB_{il}\bxi_l$ we have $S=4\E\{\sum_{i\neq l}T_i(1-T_l)\bxi_i^TB_{il}\bxi_l|\bxi\}$, so by Jensen's inequality, for $\nu>0$,
 $$
   \E e^{\nu S}\leq\E\exp\Big(4\nu\sum_{i\in I_T,\,l\notin I_T}\bxi_i^TB_{il}\bxi_l\Big).
 $$
 Given $T$ and $(\bxi_l)_{l\notin I_T}$, the exponent is a sum of independent linear forms in $(\bxi_i)_{i\in I_T}$, so its conditional moment generating function is at most $\exp(8\nu^2\lambda^2\|C_T\bxi_{I_T^c}\|^2)$, where $C_T=(B_{il})_{i\in I_T,l\notin I_T}$. Applying \eqref{eqB.1} with $s=8\nu^2\lambda^2$, and $\|C_T\|_F\leq\|B\|_F$, $\|C_T\|_2\leq\|B\|_2$, we obtain for $16\lambda^4\nu^2\|B\|_2^2<1$,
 $$
   \P(S\geq t)\leq e^{-\nu t}\E e^{\nu S}\leq\exp\left\{-\nu t+\frac{8\lambda^4\nu^2\|B\|_F^2}{1-16\lambda^4\nu^2\|B\|_2^2}\right\}.
 $$
 Take $\nu=\min\Big\{t/(32\lambda^4\|B\|_F^2),\,1/(8\lambda^2\|B\|_2)\Big\}$,
 so that $1-16\lambda^4\nu^2\|B\|_2^2\geq3/4$. If $t\leq4\lambda^2\|B\|_F^2/\|B\|_2$, the exponent is at most $-t^2/(48\lambda^4\|B\|_F^2)$; otherwise it is at most $-t/(12\lambda^2\|B\|_2)$. The same argument applied to $-S$ gives the lower tail.
 \end{proof}

 To proceed, in the following, for a function $q$ on $[0,1]$, write $\bar q_h(u)=\E\{K_{h,u}(U)q(U)\}$. For $q\equiv1$ we write $\bar f_h(u)=\E K_{h,u}(U)=\int_0^1K_{h,u}(x)f(x)\,dx$, the mean of $\hat f(u)$.
 The following lemmas concern the boundary-corrected smoothers.

 \begin{lem}\label{lemB.3}
  Assume \ref{C1}--\ref{C3}. For $q\in\{1,m_1,\ldots,m_d,\mu\}$,
  $$
   \sup_{u\in[0,1]}|\bar q_h(u)-q(u)f(u)|\leq Ch^2,\qquad \sup_{u\in[0,1]}\big|q(u)-\bar q_h(u)/\bar f_h(u)\big|\leq Ch^2 ,
  $$
  and $\inf_u\bar f_h(u)\geq\fmin/2$ for $h$ small enough.
 \end{lem}

 \begin{proof}
 Write $\bar q_h(u)=\int_0^1K_{h,u}(x)q(x)f(x)\,dx$, expand $qf$ around $u$ by \ref{C2}, and use (C3.1): the constant and linear terms reproduce $q(u)f(u)$ and the remainder is bounded by $C\int_0^1(x-u)^2|K_{h,u}(x)|\,dx\leq Ch^2$. The first bound with $q=1$ gives $\bar f_h\geq\fmin-Ch^2\geq\fmin/2$. For the ratio,
 $$
   \Big|q-\frac{\bar q_h}{\bar f_h}\Big|\leq\frac{|qf-\bar q_h|}{f}+\frac{|\bar q_h|\,|\bar f_h-f|}{f\,\bar f_h},
 $$
 and both terms are $O(h^2)$ since $|\bar q_h|\leq\|q\|_\infty\fmax\sup_u\int_0^1|K_{h,u}(x)|dx\leq C$.
 \end{proof}

 To proceed, define an event $\cD_n=\cD_{nr}\cap\cD_{nc}$, where
 $$
   \cD_{nr}=\Big\{\max_i\frac{1}{n-1}\sum_{l\neq i}|K_{il}|\leq D\Big\},\qquad
   \cD_{nc}=\Big\{\max_l\frac{1}{n-1}\sum_{i\neq l}|K_{il}|\leq D\Big\},
 $$
 and $D=\max\{\fmax C+1,\,C+1\}$ and $C$ is the constant in condition (C3.3).

 \begin{lem}\label{lemB.4}
  Assume \ref{C1} and \ref{C3}. Then $\P(\cD_n^c)\leq Cne^{-cnh}$.
 \end{lem}

 \begin{proof}
 Fix $i$ and condition on $U_i=u$. The variables $|K_{h,U_i}(U_l)|$, $l\neq i$, are independent with $\E |K_{h,u}(U_l)|\leq\fmax C\leq D-1$, $\E |K_{h,u}(U_l)|^2\leq C/h$ and $0\leq |K_{h,U_i}(U_l)|\leq C/h$ by (C3.3). Lemma \ref{lemB.1} with $\theta=1$ thus gives $\P\{(n-1)^{-1}\sum_{l\neq i}|K_{h,U_i}(U_l)|>D| U_i\}\leq2e^{-c(n-1)h}$. Conditioning instead on $U_l=v$ and using $\E|K_{h,U}(v)|\leq C$ gives the same bound for the column sums. A union bound over $i$ and $l$ completes the proof.
 \end{proof}

  For the next lemmas, index the response by $s=0$ and set $Z_{l0}=Y_l$, $m_0=\mu$, $\hat m_0=\hat\mu$, $\delta_{i0}=\delta_i^Y$, and $W_{l0}=Y_l^\ast$, $W_{ls}=Z_{ls}^\ast$ for $s=1,\ldots,d$,
 so that $Z_{ls}=m_s(U_l)+W_{ls}$ and $\delta_{is}=m_s(U_i)-\hat m_s(U_i)$ for $s\in\{0,1,\ldots,d\}$. Let $\rho_1=(\rho^2+\rho_V^2)^{1/2}$. By \ref{C4} and \ref{C9}, conditional on $U$ every $W_{\cdot s}$ is centered and sub-Gaussian with parameter $\rho_1$, and conditional on $\cU$, the vectors $(W_{l0},\ldots,W_{ld})$, $l=1,\ldots,n$, are independent, the $l$-th depending on $\cU$ only through $U_l$. Substituting $Z_{ls}=m_s(U_l)+W_{ls}$ into \eqref{eq2.3} gives the decomposition
   \begin{equation}\label{eqB.2}
     \delta_{is}=\delta_{is}^{(1)}+\delta_{is}^{(2)},\qquad
     \delta_{is}^{(1)}=m_s(U_i)-\frac{\sum_{l\neq i}K_{il}m_s(U_l)}{(n-1)\hat f(U_i)},\qquad
     \delta_{is}^{(2)}=-\frac{\sum_{l\neq i}K_{il}W_{ls}}{(n-1)\hat f(U_i)}.
   \end{equation}

 \begin{lem}\label{lemB.5}
  Assume \ref{C1}--\ref{C4} and \ref{C9}. There exist $c,C,C_0>0$ such that, for $n$ large enough, all $s\in\{0,1,\ldots,d\}$ and all $\theta\in(0,1]$ with $\theta\geq C_0\{h^2+(nh)^{-1}\}$,
  $$
    \P\Big(\max_i|\hat f(U_i)-f(U_i)|>\theta\Big)+\P\Big(\max_i|\delta_{is}|>\theta\Big)+\P\Big(\max_i|\delta^{(1)}_{is}|>\theta\Big)\leq Cn\exp(-cnh\theta^2).
  $$
  Consequently, if in addition $nh/\log(nd)\to\infty$, then $\max_{i,s}|\delta_{is}|=O_p(r_n)$, $\max_{i,s}|\delta^{(1)}_{is}|=O_p(r_n)$, where $r_n=h^2+\sqrt{\log(nd)/(nh)}$.
 \end{lem}

 \begin{proof}

 Let $C_K$ denotes the constant in (C3.3), so $|K_{h,u}(v)|\leq C_K/h$ and $\int_0^1|K_{h,u}(x)|dx\leq C_K$.
 Recall the notations $\bar m_{s,h}(u)=\E K_{u,h}(U)m_{s}(U)$, $\bar f_h(u)=\E K_{u,h}(U)f(U)$, and let
  $$
   A_{is}=\frac{1}{n-1}\sum_{l\neq i}\{K_{il}m_s(U_l)-\bar m_{s,h}(U_i)\},\,\,\, B_{is}=\frac{1}{n-1}\sum_{l\neq i}K_{il}W_{ls}, \,\,\, C_{is}=\frac{1}{n}\sum_{l\neq i}\{K_{il}-\bar f_h(U_i)\}.
  $$
 we have
  \begin{equation}\label{eqB.4}
    \left|\hat f(U_i)-f(U_i)\right|\leq \left|C_{is}\right|+\frac{1}{n}\left|K_{ii}-\bar f_h(U_i)\right|+|\bar f_h(U_i)-f(U_i)|,
  \end{equation}
 and
  \begin{align}
    |\delta_{is}|&\,\leq \left|m_s(U_i)-\frac{\bar m_{s,h}(U_i)}{\bar f_h(U_i)}\right|+\frac{|A_{is}|+|B_{is}|}{\hat f(U_i)}+\frac{|\bar m_{s,h}(U_i)||\hat f(U_i)-\bar f_h(U_i)|}{\hat f(U_i)\bar f_h(U_i)},\label{eqB.5}\\
    |\delta_{is}^{(1)}|&\,\leq \left|m_s(U_i)-\frac{\bar m_{s,h}(U_i)}{\bar f_h(U_i)}\right|+\frac{|A_{is}|}{\hat f(U_i)}+\frac{|\bar m_{s,h}(U_i)||\hat f(U_i)-\bar f_h(U_i)|}{\hat f(U_i)\bar f_h(U_i)}.\label{eqB.6}
  \end{align}
 By Lemma \ref{lemB.3} and its proof, there are constants $C_B$ and $M$ such that $\sup_u|m_s(u)-\bar m_{s,h}(u)/\bar f_h(u)|\leq C_Bh^2$, $\sup_u|\bar f_h(u)-f(u)|\leq C_Bh^2$, $\sup_u|\bar m_{s,h}(u)|\leq M$ and $\inf_u|\bar f_h(u)|\geq f_{\min}/2$ for all $s$ and small $h$. Moreover we have $|K_{ii}-\bar f_h(U_i)|/n\leq C'/(nh)$ with $C'=C_k(1+f_{\max})$.

 Fix a small constant $c_0\in (0,1/2)$. Given $U_i$, the summands of $A_{is}$ are independent, centered, bounded by $C/h$ and have variance at most $C/h$. Bernstein inequality from Lemma \ref{lemB.1} with $b=v=C/h$ gives,
   $$
    \P(|A_{is}|> c_0\theta| U_i)\leq 2\exp\left\{-\frac{(n-1)c_0^2\theta^2}{2C/h+2c_0C\theta/(3h)}\right\}\leq
    2\exp(-cnh\theta^2).
   $$
 On the other hand, given $\cU$, $W_{ls}, l\neq i$, are independent, centered and sub-Gaussian with parameter $\rho_1$, so $B_{is}$ is sub-Gaussian with variance proxy $\rho_1^2(n-1)^{-2}\sum_{l\neq i}K_{il}^2$ which is bounded above by $\rho_1^2CD/\{(n-1)h\}$ on $\cD_n$, because $K_{il}^2\leq Ch^{-1}|K_{il}|$. Hence the Hoeffding inequality from Lemma \ref{lemB.0} for sub-Gaussian variables implies that  $\P(|B_{is}|>c_0\theta,\cD_n|\cU)\leq2\exp(-cnh\theta^2)$. Similar argument leads to $\P\left(|C_{is}|\geq c_0\theta/2\right)\leq 2\exp(-cnh\theta^2)$.

 Now, choose $c_0\in (0,1/2)$ such that $c_0\leq f_{\min}/4$ and $c_0(8/f_{\min}+8M/(f_{\min}^2))\leq 1/2$, and choose $C_0\geq\max\{4C_B, 2C'/c_0\}$. For $\theta\in (0,1]$ with $\theta\geq C_0(h^2+1/(nh))$, we have $C_Bh^2\leq\theta/4$, and $|K_{ii}-\bar f_h(U_i)|/n\leq C'/(nh)\leq c_0\theta/2$. Define the event
  $$
    \cE_{is}=\cD_n\cap\{|A_{is}|\leq c_0\theta\}\cap\{|B_{is}|\leq c_0\theta\}\cap\left\{|
    C_{is}|\leq c_0\theta/2\right\}.
  $$
 Then on $\cE_{is}$, we have $|\hat f(U_i)-f(U_i)|\leq c_0\theta+C_Bh^2\leq\theta$.
 Note that $c_0\theta\leq c_0\leq f_{\min}/4$, $|\bar f_h(U_i)|\geq f_{\min}/2$ and $1/\hat f(U_i)\leq 4/f_{\min}$, then from \ref{eqB.5}, we have
  $$
   |\delta_{is}|\leq C_Bh^2+\frac{4}{f_{\min}}(c_0\theta+c_0\theta)+\frac{8Mc_0\theta}{f_{\min}^2}\leq \theta.
  $$
 Similarly, from \ref{eqB.5}, we see that the same bound holds for $|\delta_{is}^{(1)}|$. Note that
   $$
     \P(\cup_{i=1}^n\cE_{is}^c)\leq P(\cD_n^c)+\sum_{i=1}^n\left\{
      \P(|A_{is}|\geq c_0\theta)+\P(|B_{is}|\geq c_0\theta, \cD_n)+\P\left(|C_{is}|\geq \frac{c_0\theta}{2}\right)
     \right\}
   $$
 is bounded above by $Cn\exp(-cnh\theta^2)$. This proves the inequality in the lemma.

 Finally, taking $\theta=C_1r_n$ and a union bound over $s\in\{0,\ldots,d\}$ gives the $O_p(r_n)$ statements, because $(d+1)n\exp(-cC_1^2\log(nd))\to 0$ for $C_1$ large.
 \end{proof}

 The next lemma controls the cross products between the profiling errors and the profiled variables and is used in the
 proofs of Theorem \ref{thm3.1}, Lemma \ref{lemB.7} and \eqref{eqC.4}.

 Let $\bDelta=[\bdelta_1,\ldots,\bdelta_n]^T$ and $\bdelta_{\cdot s}=(\delta_{1s},\ldots,\delta_{ns})^T$ be the $s$-th column of $\bDelta$ for $s\geq1$, $\bdelta_{\cdot0}=\bdelta^Y$ and $\bm\eta=(\eta_1,\ldots,\eta_n)^T$ with $\eta_i=\vep_i-\bV_i^T\bbt$ for $i=1,\ldots,n$.

 \begin{lem}\label{lemB.6}
  Assume \ref{C1}--\ref{C5}, \ref{C7}, \ref{C9} and $nh/\log(nd)\to\infty$. Then
  $$
    \max_{k\in\cF}\max_{0\leq s\leq d}|\hcZ_k^T\bdelta_{\cdot s}|=O_p(nr_n^2),\qquad \max_{0\leq s\leq d}|\bm\eta^T\bdelta_{\cdot s}|=O_p(nr_n^2).
  $$
 \end{lem}

 \begin{proof} In the following, all the arguments are conducted under $\cD_n\cap\{\min_i \hat f(u_i)\geq f_{\min}/2\}$.
 Using the notations $\delta_{is}$ and $\delta_{is}^{(1)}$ defined in \ref{eqB.2}, $\hcZ_k^T\bdelta_{\cdot s}=\sum_i\delta_{ik}\delta_{is}+\sum_iZ^\ast_{ik}\delta_{is}$. By Lemma \ref{lemB.5}, we have $|\sum_i\delta_{ik}\delta_{is}|\leq n\max_{i,s}|\delta_{is}|^2=O_p(nr_n^2)$. Let $a_{il}=K_{il}/((n-1)\hat f(U_i))$, then
   $$
     \sum_iZ^\ast_{ik}\delta_{is}=\sum_{i=1}^nZ_{ik}^\ast\delta_{is}^{(1)}-
     \sum_{i\neq l}a_{il}Z_{ik}^\ast Z_{ls}^\ast.
   $$
 By (C4) and (C9), we can see that, given $\cU$, $\sum_{i=1}^nZ_{ik}^\ast\delta_{is}^{(1)}$ are sub-Gaussian with parameter $(\rho^2+\rho_V^2)\sum_{i=1}^n(\delta_{is}^{(1)})^2$ which is bounded above by $n(\rho^2+\rho_V^2)\max_{i,s}|\delta_{i,s}^{(1)}|^2$. By the Hoeffiding inequality from Lemma \ref{lemB.0}, we obtain
   $$
     \P\left(\left|\sum_iZ^\ast_{ik}\delta_{is}\right|\geq \theta\Big|\cU\right)
     \leq 2\exp\left(-\frac{\theta^2}{2n(\rho^2+\rho_V^2)\max_{i,s}|\delta_{i,s}^{(1)}|^2}\right).
   $$
 Take $\theta=C\sqrt{n\log(nd)}\max_{i,s}|\delta_{i,s}^{(1)}|$ for some positive constant $C$, then the above inequality implies that
   $
     \P(\left|\sum_iZ^\ast_{ik}\delta_{is}\right|\geq \theta |\cU)=2/(nd)^c
   $
  for some positive constant $c$. So by choosing $c>2$,
   $$
     \P\left\{\max_{k\in\cF, 0\leq s\leq d}\left|\sum_iZ^\ast_{ik}\delta_{is}\right|\geq C\max_{i,s}|\delta_{i,s}^{(1)}|^2\sqrt{n\log(nd)}\right\}\leq \frac{2(d+1)^2}{(nd)^{c}}\leq 8(nd)^{2-c}
   $$
  which converges to $0$, and $\max_{i,s}|\delta_{i,s}^{(1)}|\sqrt{n\log(nd)}=nO_p(r_n^2)$ by Lemma \ref{lemB.5}.

  Let $A=(a_{il})$ with $a_{ii}=0$. Then $\|A\|_\infty$, $ \|A\|_1$, $\|A\|_2$ are all bounded above by a positive constant, and $\|A\|_F^2\leq\|A\|_{\max}\sum_{i,l}|a_{il}|\leq C/h$. Set $B_{ii}=0$ and $B_{il}=(a_{il}E_{12}+a_{li}E_{21})/2$ for $i\neq l$, where $E_{12}=\be_1\be_2^T$ and $E_{21}=\be_2\be_1^T$.
  Then $B$ is symmetric, and $\sum_{i\neq l}a_{il}Z_{ik}^\ast Z_{ls}^\ast=\bxi^TB\bxi$, and after a permutation of coordinates
   $$
   B=\frac12\begin{pmatrix}0&A\\A^T&0\end{pmatrix},\qquad \|B\|_F^2=\frac{\|A\|_F^2}2,\qquad \|B\|_2=\frac{\|A\|_2}2 .
   $$
  By Lemma \ref{lemB.2} and a union bound over at most $(d+1)^2$ choices of $(k,s)$, with probability tending to one,
   $
    \max_{k,s}|\sum_{i\neq l}a_{il}Z_{ik}^\ast Z_{ls}^\ast|\leq C\{\sqrt{\log(nd)/h}+\log(nd)\}
   $
  which has the order of $O_p(nr_n^2)$ from $\log(nd)/h\leq nr_n^2$. This concludes the proof of the first claim by noting that $\P(\cD_n^c\cup\{\min_i \hat f(u_i)\leq f_{\min}/2\})\to 0$. The second claim can be proved in a similar manner, hence omitted here for the sake of brevity.
 \end{proof}

 Let $\hH=\hgam-\hGam\bbt$.
 By \eqref{eq2.4}, \eqref{eq2.45}, $\hat Y_i-\hbZ_i^T\bbt=\eta_i+\delta^Y_i-\bdelta_i^T\bbt$, we have
  $$
   \hH=\frac1n\sum_{i=1}^n\big(\Zs_i\eta_i+\bSig_V\bbt\big)+\frac1n\sum_{i=1}^n\bdelta_i\eta_i+\frac1n\hcbZ^T\big(\bdelta^Y-\bDelta\bbt\big),
  $$
 where $\bdelta^Y=(\delta^Y_1,\ldots,\delta^Y_n)^T$ and $\bDelta=[\bdelta_1,\ldots,\bdelta_n]^T$. The first term has mean zero because $\E(\Zs\eta)=-\bSig_V\bbt$, the other two terms are due to profiling. The following result provides the rate of $\hH$.

 \begin{lem}\label{lemB.7}
  Assume \ref{C1}--\ref{C5}, \ref{C7}--\ref{C9}. Then $\|\hH\|_\infty=O_p(\omega_n)$, where $\omega_n=\Big(\log d/n\Big)^{1/2}+d_0^{1/2}\,r_n^2$.
 \end{lem}

 \begin{proof} We prove the result by bounding the three terms in the decomposition of $\hH$. For the first, $\E(\Zs\eta)=\E\{(\Xs+\bV)(\vep-\bV^T\bbt)\}=-\bSig_V\bbt$ by \ref{C5} and \ref{C9}, so each coordinate $n^{-1}\sum_i\{Z^\ast_{ik}\eta_i+(\bSig_V\bbt)_k\}$ is an average of independent, centered sub-exponential variables whose $\psi_1$-norms are bounded by $C\rho_1\rho_2$, with $\rho_2=(\sigma_\varepsilon^2+\rho_V^2C_\beta^2)^{1/2}$. Bernstein's inequality and a union bound over $k\in\cF$ show that its maximum over $k$ is $O_p(\sqrt{\log d/n})$, since $\log d/n\to0$. The $k$-th coordinate of the second term is $n^{-1}\bm\eta^T\bdelta_{\cdot k}$, which is $O_p(r_n^2)$ uniformly in $k$ by Lemma \ref{lemB.6}. The $k$-th coordinate of the third term is
 $
   n^{-1}\hcZ_k^T\Big(\bdelta_{\cdot0}-\sum_{t\in\cT}\beta_t\bdelta_{\cdot t}\Big),
 $
 whose absolute value is at most $(1+\|\bbt\|_1)n^{-1}\max_{k,s}|\hcZ_k^T\bdelta_{\cdot s}|$. Since $\|\bbt\|_1\leq\sqrt{d_0}\|\bbt\|\leq\sqrt{d_0}C_\beta$ by \ref{C7}, Lemma \ref{lemB.6} shows that this term is $O_p(\sqrt{d_0}\,r_n^2)$ uniformly in $k$. Combining the three bounds gives $\|\hH\|_\infty=O_p(\omega_n)$.
 \end{proof}

\section{Proofs of the main results}\label{secC}

 Throughout, we use the following algebraic facts. If $\hGam_{\cM}$ is positive definite and $\cS\subset\cM$, then $\hGam_{\cS}$ is positive definite, the Schur complement $\bm G=\hGam_{\cM\setminus\cS}-\hGam_{\cM\setminus\cS,\cS}\hGam_{\cS}^{-1}\hGam_{\cS,\cM\setminus\cS}$ satisfies $\lamdmin(\bm G)\geq\lamdmin(\hGam_{\cM})$, and for every $\bgam\in\R^d$,
   \begin{equation}\label{eqC.1}
     \bgam_{\cM}^T\hGam_{\cM}^{-1}\bgam_{\cM}=\bgam_{\cS}^T\hGam_{\cS}^{-1}\bgam_{\cS}+\bm t^T\bm G^{-1}\bm t\geq\bgam_{\cS}^T\hGam_{\cS}^{-1}\bgam_{\cS},\qquad \bm t=\bgam_{\cM\setminus\cS}-\hGam_{\cM\setminus\cS,\cS}\hGam_{\cS}^{-1}\bgam_{\cS}.
   \end{equation}
 In particular $\Rc(\cS)\geq\Rc(\cM)$, and \eqref{eq2.5} is the case $\cM=\cS\cup\{j\}$.

\subsection{Proof of Theorem \ref{thm3.1}}\label{secC1}

 By \eqref{eq2.4}, $\hat\Gamma_{st}-\sigma_{st}=T_{1,st}+T_{2,st}+T_{2,ts}+T_{3,st}$, where
 $$
   T_{1,st}=\frac1n\sum_{i=1}^nZ^\ast_{is}Z^\ast_{it}-\sigma_{st}-\sigma_{V,st},\qquad T_{2,st}=\frac1n\sum_{i=1}^nZ^\ast_{is}\delta_{it},\qquad T_{3,st}=\frac1n\sum_{i=1}^n\delta_{is}\delta_{it},
 $$
 and $\sigma_{V,st}$ is the $(s,t)$ entry of $\bSig_V$. Note that $\E(Z^\ast_{s}Z^\ast_{t})=\sigma_{st}+\sigma_{V,st}$ by \eqref{eq2.2} and \ref{C9}. It suffices to bound each term at level $\theta/4$.  For $T_{1,st}$, by \ref{C4} and \ref{C9}, $Z^\ast_{is}$ and $Z^\ast_{it}$ are sub-Gaussian with parameter $\rho_1$, so $Z^\ast_{is}Z^\ast_{it}-\sigma_{st}-\sigma_{V,st}$ is centered sub-exponential with $\psi_1$-norm at most $C\rho_1^2$. Bernstein's inequality for sub-exponential variables gives $\P(|T_{1,st}|\geq\theta/4)\leq2\exp\{-cn\min(\theta^2,\theta)\}=2\exp(-cn\theta^2)$ for $\theta\leq1$.
 For $T_{2,st}$, by \eqref{eqB.2}, $nT_{2,st}=\sum_iZ^\ast_{is}\delta^{(1)}_{it}-\sum_{i\neq l}a_{il}Z^\ast_{is}Z^\ast_{lt}$. On $\cE_n=\cD_n\cap\{\min_{1\leq i\leq n}\hat f(U_i)\geq f_{\min}/2\}$, $|\delta^{(1)}_{it}|\leq C$ by \ref{C2}, so the first term, conditionally on $\cU$, is sub-Gaussian with variance proxy at most $Cn$, and $\P(|n^{-1}\sum_iZ^\ast_{is}\delta^{(1)}_{it}|\geq\theta/8,\cE_n|\cU)\leq2\exp(-cn\theta^2)$. For the second term, by Lemma \ref{lemB.2}, yields 
 $$
   \P\Big(\Big|\frac1n\sum_{i\neq l}a_{il}Z^\ast_{is}W_{lt}\Big|\geq\frac\theta8\,\Big|\,\cU\Big)\leq2\exp\{-c\min(n^2h\theta^2,n\theta)\}\leq2\exp(-cnh\theta^2)
 $$
 on $\cE_n$. Integrating over $\cU$ and adding $\P(\cE_n^c)\leq Cne^{-cnh\theta^2}$ by Lemma \ref{lemB.5} gives $\P(|T_{2,st}|\geq\theta/4)\leq Cne^{-cnh\theta^2}$.  Finally for $T_{3,st}$, note that $|T_{3,st}|\leq\max_i|\delta_{is}|\max_i|\delta_{it}|$, we have
 $$
   \P(|T_{3,st}|\geq\theta/4)\leq\P\Big(\max_i|\delta_{is}|\geq\tfrac{\sqrt\theta}2\Big)+\P\Big(\max_i|\delta_{it}|\geq\tfrac{\sqrt\theta}2\Big)\leq Cne^{-cnh\theta}\leq Cne^{-cnh\theta^2}
 $$
 by Lemma \ref{lemB.5}, which applies because $\sqrt\theta/2\geq C_0\{h^2+(nh)^{-1}\}$ under the stated lower bound on $\theta$. Combining the three terms completes the proof of the first claim in the theorem.

 For the second claim, note that for $|\cM|\leq\kappa_n$, $\|\hGam_{\cM}-\bSig_{\cM}\|_2\leq\|\hGam_{\cM}-\bSig_{\cM}\|_\infty\leq\kappa_n\max_{s,t}|\hat\Gamma_{st}-\sigma_{st}|$. By \ref{C6}, $\lamdmin(\bSig_{\cM})>2\taumin$ and $\lamdmax(\bSig_{\cM})<\taumax/2$, and $\taumin<\taumax/4$. Hence, by Weyl's inequality, on the event $\{\max_{s,t}|\hat\Gamma_{st}-\sigma_{st}|<\theta_n\}$ with $\theta_n=\taumin/\kappa_n$,
  \begin{align*}
    &\, \lambda_{\min}(\hGam_{\cM})\geq \lambda_{\min}(\bSig_{\cM})-\|\hGam_{\cM}-\bSig_{\cM}\|_2\geq 2\tau_{\min}-\tau_{\min}=\tau_{\min},\\
    &\, \lambda_{\max}(\hGam_{\cM})\leq \lambda_{\max}(\bSig_{\cM})+\|\hGam_{\cM}-\bSig_{\cM}\|_2\leq \frac{\tau_{\max}}{2}+\frac{\tau_{\max}}{4}\leq\tau_{\max}.
  \end{align*}
 Therefore, the second claim can be established if we can show that the event $\{\max_{s,t}|\hat\Gamma_{st}-\sigma_{st}|<\theta_n\}$ has probability tending to $1$. In fact, note that $\{h^2+(nh)^{-1}\}^2\leq2n^{-4\alpha}+2n^{-2(1-\alpha)}$, while $\xi_0+2\ximin<4\alpha$ and $\xi_0+2\ximin<2(1-\alpha)$ by \ref{C8}, so for large $n$, $\theta_n\leq1$ and $\theta_n\geq C_0\{h^2+(nh)^{-1}\}^2$. By the first claim just proved and a union bound over $(s,t)$, we obtain
 $$
   \P\Big(\max_{s,t}|\hat\Gamma_{st}-\sigma_{st}|\geq\theta_n\Big)\leq Cd^2n\exp\big(-c\,nh\,\taumin^2\kappa_n^{-2}\big)$$$$
   \leq C\exp\big\{2\nu n^{\xi}+\log n-c\,n^{1-\alpha-2\xi_0-4\ximin}\big\}\to0,
 $$
 since $1-\alpha-2\xi_0-4\ximin>\xi$ by \ref{C8}. \hfill$\square$\vskip 0.1in

 \noindent{\it Remark:} Let $\cA_n$ denote the event \eqref{eq3.1} in Theorem \ref{thm3.1}. On $\cA_n$, for every $\cS$ and $j\notin\cS$ with $|\cS|+1\leq\kappa_n$,
   \begin{equation}\label{eqC.2}
     \tau_0\leq\taumin\leq s_j(\cS)\leq\hat\Gamma_{jj}\leq\taumax,
   \end{equation}
 and $\lamdmin(\hGam_{\cS\cup\{j\}})\geq\taumin\geq\tau_1$. Hence neither the constraint $s_j\geq\tau_0$ nor the safeguard is active during the first $\kappa_n-1$ steps, and these steps are corrected steps.\vskip 0.1in

 Before proving Theorems 3.2 and 3.3, we record two facts. The first is
 \begin{equation}\label{eqC.3}
   \sqrt{\kappa_nd_0}\;\omega_n/\beta_{\min}\to 0, 
 \end{equation}
which follows from (C7) and (C8). Indeed, $\sqrt{\kappa_nd_0}/\beta_{\min}\leq Cn^{\xi_0+2\ximin}$, and since $r_n^2\leq C(n^{-4\alpha}+n^{\xi+\alpha-1})$, the left-hand side of \eqref{eqC.3} is at most
 $$ 
  C\big\{n^{\xi_0+2\ximin+(\xi-1)/2}+n^{3\xi_0/2+2\ximin-4\alpha}+n^{3\xi_0/2+2\ximin+\xi+\alpha-1}\big\},
 $$
 and each exponent is negative because $\alpha+\xi+2\xi_0+4\ximin<1$ and $3\xi_0+4\ximin<8\alpha$.
 Second, by Theorem \ref{thm3.1}, Lemmas \ref{lemB.5}--\ref{lemB.7} and \eqref{eqC.3}, with probability tending to one,
 we have
   \begin{equation}\label{eqC.4}
     \frac{\sigma_0^2}2\leq\min_{|\cS|\leq\kappa_n-d_0}\Rc(\cS)\leq\max_{|\cS|\leq\kappa_n}\Rc(\cS)\leq\Rc(\emptyset)\leq C_Y,\qquad C_Y=2\E(Y^\ast)^2+1 .
   \end{equation}
 To prove \eqref{eqC.4}, note that conditional on $\cA_n$, for $|\cS|\leq\kappa_n$, $\Rc(\cS)=\Rc(\emptyset)-\hgam_{\cS}^T\hGam_{\cS}^{-1}\hgam_{\cS}\leq\Rc(\emptyset)$, and $\Rc(\emptyset)=n^{-1}\|\hbY\|^2\leq2n^{-1}\sum_i(Y_i^\ast)^2+2\max_i|\delta^Y_i|^2\leq C_Y$ with probability tending to one by the law of large numbers and Lemma \ref{lemB.5}. For the lower bound, let $|\cS|\leq\kappa_n-d_0$ and $\cM=\cS\cup\cT$, so that $|\cM|\leq\kappa_n$ and $\Rc(\cS)\geq\Rc(\cM)$ by \eqref{eqC.1}. Since $\bbt$ is supported on $\cM$, $\hgam_{\cM}=\hGam_{\cM}\bbt_{\cM}+\hH_{\cM}$, and since $\hat Y_i-\hbZ_i^T\bbt=\eta_i+\delta^Y_i-\bdelta_i^T\bbt$,
 \begin{align*}
   \frac1n\|\hbY\|^2=&\, \frac1n\|\hbY-\hcbZ\bbt\|^2+2\bbt^T\hgam-\bbt^T\big(\hGam+\bSig_V\big)\bbt\\
   =&\, \frac1n\|\hbY-\hcbZ\bbt\|^2+\bbt^T\hGam\bbt+2\bbt^T\hH-\bbt^T\bSig_V\bbt .
 \end{align*}
 Hence
 \begin{align*}
   \Rc(\cM)=&\, \frac1n\|\hbY\|^2-\big(\bbt_{\cM}^T\hGam_{\cM}\bbt_{\cM}+2\bbt_{\cM}^T\hH_{\cM}+\hH_{\cM}^T\hGam_{\cM}^{-1}\hH_{\cM}\big)\\
   =&\,\frac1n\|\hbY-\hcbZ\bbt\|^2-\bbt^T\bSig_V\bbt-\hH_{\cM}^T\hGam_{\cM}^{-1}\hH_{\cM},
 \end{align*}
 which does not depend on $\cS$ except through the last term which is at most $\kappa_n\|\hH\|_\infty^2/\taumin$, which is $o_p(1)$ uniformly in $\cS$ by Lemma \ref{lemB.7} and \eqref{eqC.3}. Next, with $\bm e=\bdelta^Y-\bDelta\bbt$,
 $
   n^{-1}\|\hbY-\hcbZ\bbt\|^2=n^{-1}\sum_{i=1}^n\eta_i^2+2n^{-1}\bm\eta^T\bm e+n^{-1}\|\bm e\|^2 .
 $
 Since $\eta_i^2$ are i.i.d.\ with uniformly bounded variance, $n^{-1}\sum_i\eta_i^2=\E\eta^2+o_p(1)=\E\vep^2+\bbt^T\bSig_V\bbt+o_p(1)$, using the independence of $\bV$ and $\vep$. By Lemmas \ref{lemB.5} and \ref{lemB.6}, $n^{-1}|\bm\eta^T\bm e|\leq(1+\|\bbt\|_1)O_p(r_n^2)=O_p(\sqrt{d_0}\,r_n^2)$ and $n^{-1}\|\bm e\|^2\leq(1+\|\bbt\|_1)^2O_p(r_n^2)=O_p(d_0r_n^2)$, and both are $o_p(1)$ because $d_0r_n^2\leq Cn^{\xi_0}(n^{-4\alpha}+n^{\xi+\alpha-1})\to0$ by \ref{C8}. Therefore $\Rc(\cS)\geq\E\vep^2-o_p(1)\geq\sigma_0^2/2$ uniformly in $|\cS|\leq\kappa_n-d_0$, with probability tending to one, by \ref{C5}.

 Unlike \cite{wang2009} and \cite{LiangWangTsai2012}, whose arguments rest on the projection representation of RSS, the corrected criterion $\Rc$ admits no such representation since $\hat\Gamma$ is indefinite, the proof therefore works directly with the moment equation $\hgam=\hGam\bbt+\hH$ which requires only coordinatewise concentration and yields the sharper bound $K_n=O(n^{\xi_0+2\xi_{\min}})$. Now we are ready to prove Theorem \ref{thm3.2}.

\subsection{Proof of Theorem \ref{thm3.2}}\label{secC2}

 Choose $C_\kappa>C_K+\nu$, so that $K_n+d_0\leq\kappa_n$ for large $n$.
 By Lemma \ref{lemB.7} and \eqref{eqC.3},
 $\sqrt{\kappa_nd_0}\,\|\hH\|_\infty/\beta_{\min}=o_p(1)$. Hence, by
 Theorem \ref{thm3.1} and \eqref{eqC.4}, the event
 $$
   \cE_n^\ast=\cA_n\cap\{\eqref{eqC.4}\text{ holds}\}\cap
   \Big\{\Big(1+\frac{\taumax}{\taumin}\Big)\sqrt{\kappa_n}\,\|\hH\|_\infty
   \leq\frac{\taumin\beta_{\min}}{2\sqrt{d_0}}\Big\}
 $$
 satisfies $\P(\cE_n^\ast)\to 1$. From now on, we work on $\cE_n^\ast$. By \eqref{eqC.2} the path is well defined for $k\leq\kappa_n-1$, and by \eqref{eq2.5},
 $\Omega(k):=\Rc(\cS^{(k)})-\Rc(\cS^{(k+1)})=\max_{j\notin\cS^{(k)}}D_j(\cS^{(k)}).$

 Fix $k<K_n$ with $\cT\not\subseteq\cS^{(k)}$, and write $\cS=\cS^{(k)}$, $\cT'=\cT\setminus\cS\neq\emptyset$ and $\cM=\cS\cup\cT'$, so that $|\cM|\leq K_n+d_0\leq\kappa_n$. Since $\bbt$ is supported on $\cT\subseteq\cM$, $\hH=\hgam-\hGam\bbt$ gives, for $j\in\cT'$,
  $$
    \hat\gamma_j=\hGam_{j\cS}\bbt_{\cS}+\hGam_{j\cT'}\bbt_{\cT'}+\hat H_j,\quad
    \hat\bgam_{\cS}=\hGam_{\cS}\bbt_{\cS}+\hGam_{\cS\cT'}\bbt_{\cT'}+\hat H_{\cS}.
  $$
 Then, $t_j(\cS)=\hat\gamma_j-\hGam_{j\cS}\hGam_{\cS}^{-1}\hgam_{\cS}=(\bm G\bbt_{\cT'})_j+e_j$, $e_j=\hat H_j-\hGam_{j\cS}\hGam_{\cS}^{-1}\hH_{\cS}$,
 where $\bm G=\hGam_{\cT'}-\hGam_{\cT'\cS}\hGam_{\cS}^{-1}\hGam_{\cS\cT'}$ is the Schur complement of $\hGam_{\cS}$ in $\hGam_{\cM}$, and the terms involving $\bbt_{\cS}$ cancel. On $\cA_n$, $\|\hGam_{j\cS}\|\leq\lamdmax(\hGam_{\cS\cup\{j\}})\leq\taumax$ and $\|\hGam_{\cS}^{-1}\|_2\leq\taumin^{-1}$, so
 $$
   \max_{j\in\cT'}|e_j|\leq\Big(1+\frac{\taumax}{\taumin}\sqrt{\kappa_n}\Big)
   \|\hH\|_\infty\leq\frac{\taumin\beta_{\min}}{2\sqrt{d_0}} .
 $$
 For $(\bm G\bbt_{\cT'})_j$, $\lamdmin(\bm G)\geq\taumin$ and the Cauchy--Schwarz inequality give
 $$
   \taumin\|\bbt_{\cT'}\|^2\leq\bbt_{\cT'}^T\bm G\bbt_{\cT'}\leq\|\bbt_{\cT'}\|_1\max_{j\in\cT'}|(\bm G\bbt_{\cT'})_j|\leq\sqrt{d_0}\,\|\bbt_{\cT'}\|\max_{j\in\cT'}|(\bm G\bbt_{\cT'})_j|,
 $$
 so that $\max_{j\in\cT'}|(\bm G\bbt_{\cT'})_j|\geq\taumin\|\bbt_{\cT'}\|/\sqrt{d_0}\geq\taumin\beta_{\min}/\sqrt{d_0}$.  Hence there is $j^\ast\in\cT'$ with $|t_{j^\ast}(\cS)|\geq\taumin\beta_{\min}/(2\sqrt{d_0})$, and by \eqref{eqC.2}, \ref{C7} and \ref{C8},
   \begin{equation}\label{eqC.5}
     \Omega(k)\geq D_{j^\ast}(\cS)=\frac{t_{j^\ast}(\cS)^2}{s_{j^\ast}(\cS)}\geq\frac{\taumin^2\beta_{\min}^2}{4\taumax d_0}\geq c_1n^{-\xi_0-2\ximin},\qquad c_1=\frac{\taumin^2\nu_\beta^2}{4\taumax\nu}.
   \end{equation}

 Now suppose that $\cT\not\subseteq\cS^{(K_n)}$ on $\cE_n^\ast$. Since the path is nested, $\cT\not\subseteq\cS^{(k)}$ for every $k<K_n$, and by \eqref{eqC.4} and \eqref{eqC.5},
 $$
   C_Y\geq\Rc(\emptyset)-\Rc(\cS^{(K_n)})=\sum_{k=0}^{K_n-1}\Omega(k)\geq K_nc_1n^{-\xi_0-2\ximin}\geq C_Kc_1,
 $$
 because $\Rc(\cS^{(K_n)})\geq\sigma_0^2/2>0$. This is impossible when $C_K>C_Y/c_1$.  
 Hence $\cT\subseteq\cS^{(K_n)}$ on $\cE_n^\ast$, and $\P(\cT\subseteq\cS^{(K_n)})\geq\P(\cE_n^\ast)\to 1$. \hfill$\square$

\subsection{Proof of Theorem \ref{thm3.3}}\label{secC3}

 We work on the event $\cE_n^\ast$ in the proof of Theorem \ref{thm3.2}, on which $\cT\subseteq\cS^{(K_n)}$, and let $k^\ast=\min\{k:\cT\subseteq\cS^{(k)}\}\leq K_n$. By \eqref{eqC.2} and \eqref{eqC.4}, for all $k\leq k^\ast$ the matrix $\hGam_{\cS^{(k)}}$ is positive definite and $\sigma_0^2/2\leq\Rc(\cS^{(k)})\leq C_Y$, so these models belong to $\cA$ in \eqref{eq2.6}.

 On the event $\cA_n$, $\hat\Gamma_{jj}\geq\taumin$ for every $j$, and $\sigma_{V,jj}\leq\rho_V^2$ because \ref{C9} implies $\bSig_V\preceq\rho_V^2\bI_d$. Hence $1\leq\hat\phi_0\leq1+\rho_V^2/\taumin$. Moreover $\mathrm{RSS}(\cM)\leq n^{-1}\|\hbY\|^2\leq C_Y$. Therefore, for $k\leq k^\ast$,
 $
   0\leq\hat\phi(\cS^{(k)})\leq\bar\phi:=2\Big(1+\rho_V^2/\taumin\Big)C_Y/\sigma_0^2,
 $
 and the same bound holds trivially when $\hat\phi\equiv1$.

 For $k<k^\ast$, \eqref{eqC.5} gives
 $$
   \log\frac{\Rc(\cS^{(k)})}{\Rc(\cS^{(k+1)})}=\log\Big\{1+\frac{\Omega(k)}{\Rc(\cS^{(k+1)})}\Big\}\geq\log\Big(1+\frac{c_1}{C_Y}n^{-\xi_0-2\ximin}\Big)\geq\frac{c_1}{2C_Y}n^{-\xi_0-2\ximin}
 $$
 for $n$ large, using $\log(1+x)\geq x/2$ for $0\leq x\leq1$. Let $p_n=n^{-1}(\log n+2\log d)\leq Cn^{\xi-1}$. For $m<k^\ast$, summing over $k=m,\ldots,k^\ast-1$ and using $\hat\phi(\cS^{(m)})\geq0$,
 $$
   \EBIC(\cS^{(m)})-\EBIC(\cS^{(k^\ast)})\geq(k^\ast-m)\frac{c_1}{2C_Y}n^{-\xi_0-2\ximin}-\bar\phi\,k^\ast p_n$$$$\geq\frac{c_1}{2C_Y}n^{-\xi_0-2\ximin}-C\bar\phi\,n^{\xi_0+2\ximin+\xi-1},
 $$
 because $k^\ast\leq K_n\leq Cn^{\xi_0+2\ximin}$. The right-hand side is positive for $n$ large, since $\xi+2\xi_0+4\ximin<1$ by \ref{C8}. Thus $\EBIC(\cS^{(m)})>\EBIC(\cS^{(k^\ast)})$ for every $m<k^\ast$, so $\hat m\geq k^\ast$. Since the solution path is nested, $\cT\subseteq\cS^{(k^\ast)}\subseteq\cS^{(\hat m)}=\hcM$ on
 $\cE_n^\ast$. Hence $\P(\cT\subseteq\hcM)\geq\P(\cE_n^\ast)\to 1$. \hfill$\square$

\subsection{Proof of Theorem \ref{thm3.45}}\label{secC45}

\begin{proof} 
Let $\cM$ be such that $\hGam_{\cM}$ is positive definite and $j\in\cM$. Then similar to \eqref{eq2.5}, by the block-inverse matrix formula, we can show that
 $$
  D_j(\cM\setminus\{j\})=\Rc(\cM\setminus\{j\})-\Rc(\cM)=\hat\beta_{\cM,j}^2/(\hGam_{\cM}^{-1})_{jj}\geq 0.
 $$
In fact, $\hat\beta_{\cM,j}^2/(\hGam_{\cM}^{-1})_{jj}$ is the same as $t_j^2/s_j$ with $s_j=s_j(\cS)=\hat\Gamma_{jj}-\hGam_{j\cS}\hGam_{\cS}^{-1}\hGam_{\cS j}>0$, $t_j=t_j(\cS)=\hat\gamma_j-\hGam_{j\cS}\hGam_{\cS}^{-1}\hgam_{\cS}$, where $\cS=\cM\setminus\{j\}$. So backward elimination removes the covariate whose forward decrease is the smallest given others, and $\Rc(\cM_m)$ is nondecreasing as $m$ decreases.

Since $\bbt$ is supported on $\cT\subseteq\cM$, the moment equation $\hgam=\hGam\bbt+\hH$ restricted to $\cM$ implies that $\hgam_{\cM}=\hGam_{\cM}\bbt_{\cM}+\hH_{\cM}$. Hence, over $\cA_n$,  $\hbbt_{\cM}-\bbt_{\cM}=\hGam_{\cM}^{-1}\hH_{\cM}$. Denote $\delta_n=\taumin^{-1}\sqrt{\kappa_n}\,\|\hH\|_\infty$, then
 $
\|\hbbt_{\cM}-\bbt_{\cM}\|_\infty\leq\|\hGam_{\cM}^{-1}\|_2\|
\hH_{\cM}\|\leq\taumin^{-1}\sqrt{|\cM|}\,\|\hH\|_\infty\leq\delta_n,
 $
and the diagonal of $\hGam_{\cM}^{-1}$ lies between its extreme eigenvalues $1/\taumax$ and $1/\taumin$ on $\cA_n$, in particular, $\taumax^{-1}\leq(\hGam_{\cM}^{-1})_{jj}\leq \taumin^{-1}$ for $j\in\cM$.

Let $c=\min\{1/2,\ \tfrac14\sqrt{\taumin/\taumax}\}$ and
 $$
  \cE_n=\cA_n\cap\{\text{(C.4) holds}\}\cap\{\cT\subseteq\tcM,\ |\tcM|\leq\kappa_n-d_0\}\cap\{\delta_n\leq c\,\beta_{\min}\}.
 $$
By Theorem 3.1, (C.4) and the additional assumption on $\tcM$, the first three events have probability tending to one. By Lemma B.8 and \eqref{eqC.3}, $\delta_n/\beta_{\min}=\taumin^{-1}\{\|\hH\|_\infty/\omega_n\}\{\sqrt{\kappa_n}\,\omega_n/\beta_{\min}\}$ is the order of $o_p(1)$. Hence $\P(\cE_n)\to 1$. In the following, we work on $\cE_n$.

Since $|\tcM|\leq\kappa_n$, $\hGam_{\tcM}$ is positive definite on $\cA_n$, so the replacement in Step 2 does not occur, and every $\hGam_{\cM_m}$ is positive definite. Note that $\Rc(\cM_m)\geq\Rc(\tcM)\geq\sigma_0^2/2>0$ for all $m$, using (C.4), $|\tcM|\leq\kappa_n-d_0$ and the non-increasing of $\Rc(\cM_{m})$ over $m$, we know that Step 4 minimizes over all $m\in\{1,\dots,\tilde k\}$.

Let $\cM$ satisfy $\cT\subseteq\cM\subseteq\tcM$. Based on the previous discussion, we have that for $j\in\cT$: $|\hat\beta_{\cM,j}|\geq|\beta_j|-\delta_n\geq(1-c)\beta_{\min}\geq\beta_{\min}/2$, so
 $$
 D_j(\cM\setminus\{j\})\geq\taumin\hat\beta_{\cM,j}^2\geq\frac{\taumin\beta_{\min}^2}{4}
 $$
and for $j\in\cM\setminus\cT$: $\beta_j=0$, so $|\hat\beta_{\cM,j}|\leq\delta_n\leq c\beta_{\min}$ and
$$
D_j(\cM\setminus\{j\})\leq\taumax\hat\beta_{\cM,j}^2\leq\taumax c^2\beta_{\min}^2\leq\frac{\taumin\beta_{\min}^2}{16}.
$$
Hence every inactive predictor in $\cM$ is more likely to remove than every active one.

We show by backward induction that $\cT\subseteq\cM_m$ for $m=\tilde k,\tilde k-1,\dots,d_0$. For $m=\tilde k$ this is implied by the assumption on $\tcM$. If $\cT\subseteq\cM_m$ and $m>d_0$, then $\cM_m\setminus\cT\neq\emptyset$, and by the above discussion,  the minimizer $j_m$ is inactive, so $\cT\subseteq\cM_{m-1}$. At $m=d_0$, $\cT\subseteq\cM_{d_0}$ and $|\cM_{d_0}|=d_0=|\cT|$, that is $\cM_{d_0}=\cT$.  Therefore, the solution path passes through $\cT$.

Now we claim that EBIC does not stop below $d_0$. Let $m<d_0$. The predictor $j_{d_0}$ removed from $\cM_{d_0}=\cT$ is active, so 
  $$
   \Rc(\cM_m)\geq\Rc(\cM_{d_0-1})=\Rc(\cT)+
   D(\cT\setminus\{j_{d_0}\})\geq\Rc(\cT)+\frac{\taumin\beta_{\min}^2}{4}.
  $$
Since $\Rc(\cT)\leq\Rc(\emptyset)\leq C_Y$ by (C.4), and $x:=\taumin\beta_{\min}^2/(4C_Y)\leq\taumin C_\beta^2/(4C_Y)=:x_0$ by (C7), using $\log(1+x)\geq x/(1+x_0)$,
 $$
   \log\Rc(\cM_m)-\log\Rc(\cT)\geq\log(1+x)\geq\frac{\taumin}{4C_Y(1+x_0)}\,\beta_{\min}^2\geq c_2\,n^{-2\ximin},
 $$
with $c_2=\taumin\nu_\beta^2/\{4C_Y(1+x_0)\}$. Note that $(d_0-m)p_n\leq d_0p_n\leq Cn^{\xi_0+\xi-1}$. Therefore
$
\mathrm{EBIC}(\cM_m)-\mathrm{EBIC}(\cT)\geq c_2n^{-2\ximin}-Cn^{\xi_0+\xi-1}>0
$
for large $n$, because $\xi_0+\xi+2\ximin<1$ by (C8). Therefore, we must have $\hat m\geq d_0$. Note that the backward path is nested, so $\hcM=\cM_{\hat m}\supseteq\cM_{d_0}=\cT$ on $\cE_n$, and trivially $\hcM\subseteq\tcM$. Hence $\P(\cT\subseteq\hcM)\geq\P(\cE_n)\to 1$. 
\end{proof}

\subsection{Proof of Theorem \ref{thm3.4}}\label{secC5}

 Let $\bm D_i=(\bZ_{i1}-\bZ_{i2})/2=(\bV_{i1}-\bV_{i2})/2$, so that $\hat\bSig_V=n^{-1}\sum_i\bm D_i\bm D_i^T$. The vectors $\bm D_1,\ldots,\bm D_n$ are independent, centered, and $\E(\bm D_i\bm D_i^T)=\mathrm{Cov}(\tilde\bV)/2=\bSig_V$. By \ref{C9r} and independence of $\bV_{i1}$ and $\bV_{i2}$, $\E\exp(\bm a^T\bm D_i)\leq\exp(\rho_V^2\|\bm a\|^2/4)$, so every coordinate of $\bm D_i$ is sub-Gaussian and $D_{is}D_{it}-\sigma_{V,st}$ is centered sub-exponential with $\psi_1$-norm at most $C\rho_V^2$. Bernstein's inequality for sub-exponential variables gives $\P(|\hat\sigma_{V,st}-\sigma_{V,st}|\geq\theta)\leq2\exp\{-cn\min(\theta^2,\theta)\}=2\exp(-cn\theta^2)$ for $\theta\leq1$. A union bound over the $d^2$ entries with $\theta=C(\log d/n)^{1/2}$, which is at most one for large $n$ because $\log d/n\to0$ by \ref{C8}, gives the second statement. This concludes the proof of part (i) of Theorem \ref{thm3.4}.

 The averaged measurement error $\bV_i=(\bV_{i1}+\bV_{i2})/2$ is independent of $(\bX_i,U_i,\vep_i)$, has mean zero and covariance $\bSig_V$, and satisfies $\E\exp(\bm a^T\bV_i)\leq\exp(\rho_V^2\|\bm a\|^2/4)$. Hence \ref{C9} holds for $(\bZ_i,U_i,Y_i)$, and all results of Section \ref{sec3} hold for the matrix $\hGam$ computed with the true $\bSig_V$. Write $\bDelta_V=\hat\bSig_V-\bSig_V$, $\tilde\bGamma=\hGam-\bDelta_V$ for the corrected Gram matrix computed with $\hat\bSig_V$, and $\tilde{\bm H}=\hgam-\tilde\bGamma\bbt=\hH+\bDelta_V\bbt$ for the corresponding score.

 Now we show that Theorem \ref{thm3.1} continues to hold when $\bSig_V$ is replaced by $\hat\bSig_V$. In fact, for $\theta\in(0,1]$ with $\theta\geq2C_0\{h^2+(nh)^{-1}\}^2$, the first part of Theorem \ref{thm3.1} and part (i) give
 $$
   \P(|\tilde\Gamma_{st}-\sigma_{st}|\geq\theta)\leq\P(|\hat\Gamma_{st}-\sigma_{st}|\geq\theta/2)+\P(|\Delta_{V,st}|\geq\theta/2)\leq Cn\exp(-cnh\theta^2),
 $$
 so the first part of Theorem \ref{thm3.1} holds for $\tilde\bGamma$ with different constants. Since the proof of the second part of Theorem \ref{thm3.1} uses only this entrywise inequality, Theorem \ref{thm3.1} holds for $\tilde\bGamma$. Denote the corresponding event by $\tilde\cA_n$.

 A parallel result to Lemma \ref{lemB.7} can be derived as follows. By \ref{C7} and part (i),
 $$
   \|\bDelta_V\bbt\|_\infty\leq\|\bbt\|_1\|\bDelta_V\|_{\max}\leq d_0^{1/2}C_\beta\,O_p\big((\log d/n)^{1/2}\big).
 $$ Together with Lemma \ref{lemB.7}, this implies $\|\tilde{\bm H}\|_\infty=O_p(\tilde\omega_n)$ with $\tilde\omega_n=\omega_n+(d_0\log d/n)^{1/2}$.
 As for the corresponding bounds \eqref{eqC.3} and \eqref{eqC.4}, note that with $\tilde\omega_n$ in place of $\omega_n$, \eqref{eqC.3} requires $n^{\xi_0+2\ximin}\Big(d_0\log d/n\Big)^{1/2}\leq Cn^{(3\xi_0+4\ximin+\xi-1)/2}\to 0$,
 which is ensured by $\xi+3\xi_0+4\ximin<1$. For \eqref{eqC.4}, the argument in Section~\ref{secC1} applies with $\tilde\bGamma$ and $\tilde{\bm H}$, except that the identity for $\Rc(\cM)$ becomes
 $
   \Rc(\cM)=n^{-1}\|\hbY-\hcbZ\bbt\|^2-\bbt^T\hat\bSig_V\bbt-\tilde{\bm H}_{\cM}^T\tilde\bGamma_{\cM}^{-1}\tilde{\bm H}_{\cM}.
 $
 Since $|\bbt^T\bDelta_V\bbt|\leq\|\bbt\|_1^2\|\bDelta_V\|_{\max}=O_p\big(d_0(\log d/n)^{1/2}\big)=o_p(1)$ by $\xi+2\xi_0<1$, the lower bound $\Rc(\cS)\geq\sigma_0^2/2$ continues to hold with probability tending to one. The upper bound in \eqref{eqC.4} does not involve $\bSig_V$.

 Finally, Theorems \ref{thm3.2}, \ref{thm3.3} and \ref{thm3.45} for the replicated case thus can be established. The proofs in Sections \ref{secC2}, \ref{secC3} and \ref{secC45} use only the eigenvalue bounds on $\tilde\cA_n$, the bound on $\|\tilde{\bm H}\|_\infty$, \eqref{eqC.3}, \eqref{eqC.4} and algebraic identities that hold for any symmetric matrix in place of $\hGam$. The only other use of $\bSig_V$ is the bound $\sigma_{V,jj}\leq\rho_V^2$ in the bound on $\hat\phi_0$, which is replaced by $\hat\sigma_{V,jj}\leq\rho_V^2+1$, valid with probability tending to one by part (i). For Theorem \ref{thm3.45}, note in addition that Step 1 of CPFR-BE, the naive PFR, does not involve $\bSig_V$, so its assumption on $\tilde{\cM}$ is unaffected; Step 2 makes no replacement on $\tcA_n$ because $|\tilde{\cM}|\leq\kappa_n$; and Steps 3--4 use only $\tGam$, $\hgam$ and $\tRc$ with the uncalibrated penalty. Hence all three theorems hold with $\hat\bSig_V$ in place of $\bSig_V$. \hfill$\square$

\end{document}